\documentclass[final,5p,times,twocolumn]{elsarticle}
\newif\ifjournal
\journalfalse

\usepackage[utf8]{inputenc}
\usepackage[T1]{fontenc}
\usepackage{lmodern}
\usepackage{amsmath,amssymb,amsthm}
\usepackage{algorithm}
\usepackage[noend]{algpseudocode}
\usepackage{graphicx}
\usepackage{booktabs}
\usepackage{adjustbox}
\usepackage{xcolor}
\usepackage{lineno}
\usepackage{placeins}
\usepackage{array}
\usepackage[colorlinks=true,linkcolor=blue!60!black,citecolor=blue!60!black,urlcolor=blue!60!black]{hyperref}
\usepackage{float}
\usepackage{cuted}
\newtheorem{proposition}{Proposition}
\theoremstyle{remark}

\newcommand{\hd}{HD-CGS}
\newcommand{\ld}{LD-CGS}
\newcommand{\best}[1]{{\boldmath #1}}
\newcommand{\pend}{\mbox{\textcolor{red}{pending}}}
\makeatletter
\newcommand{\hdset}[2]{\expandafter\def\csname hdnum@#1\endcsname{#2}}
\def\num#1{\@ifundefined{hdnum@#1}{\pend}{\@nameuse{hdnum@#1}}}
\makeatother
\hdset{a.henon.pca.best}{6.0\times10^{-15}}
\hdset{a.henon.pca.gain}{1.00}
\hdset{a.henon.pca.iso}{6.0\times10^{-15}}
\hdset{a.lozi.opg.best}{2.4\times10^{-3}}
\hdset{a.lozi.opg.gain}{1.08}
\hdset{a.lozi.opg.iso}{2.6\times10^{-3}}
\hdset{a.lozi.pca.best}{2.6\times10^{-3}}
\hdset{a.lozi.pca.gain}{1.00}
\hdset{a.lozi.pca.iso}{2.6\times10^{-3}}
\hdset{ab.1.fullwindowlp}{2.6\times10^{-1}}
\hdset{ab.1.hdcgsv0}{1.5\times10^{-15}}
\hdset{ab.1.hinged}{5.2\times10^{-8}}
\hdset{ab.1.hingedcap30}{1.9\times10^{-15}}
\hdset{ab.1.medianall}{1.0\times10^{-15}}
\hdset{ab.1.splatsel}{4.2\times10^{-6}}
\hdset{ab.2.fullwindowlp}{2.6\times10^{-1}}
\hdset{ab.2.hdcgsv0}{1.0\times10^{-15}}
\hdset{ab.2.hinged}{2.2\times10^{-8}}
\hdset{ab.2.hingedcap30}{4.5\times10^{-5}}
\hdset{ab.2.medianall}{7.3\times10^{-8}}
\hdset{ab.2.splatsel}{1.4\times10^{-5}}
\hdset{ab.20.fullwindowlp}{2.6\times10^{-1}}
\hdset{ab.20.hdcgsv0}{2.8\times10^{-9}}
\hdset{ab.20.hinged}{4.8\times10^{-6}}
\hdset{ab.20.hingedcap30}{2.3\times10^{-7}}
\hdset{ab.20.medianall}{2.9\times10^{-7}}
\hdset{ab.20.splatsel}{1.2\times10^{-5}}
\hdset{ab.21.fullwindowlp}{2.6\times10^{-1}}
\hdset{ab.21.hdcgsv0}{3.6\times10^{-15}}
\hdset{ab.21.hinged}{6.1\times10^{-6}}
\hdset{ab.21.hingedcap30}{1.1\times10^{-15}}
\hdset{ab.21.medianall}{4.2\times10^{-15}}
\hdset{ab.21.splatsel}{4.8\times10^{-6}}
\hdset{ab.22.fullwindowlp}{2.6\times10^{-1}}
\hdset{ab.22.hdcgsv0}{9.3\times10^{-16}}
\hdset{ab.22.hinged}{1.7\times10^{-8}}
\hdset{ab.22.hingedcap30}{4.0\times10^{-9}}
\hdset{ab.22.medianall}{9.9\times10^{-16}}
\hdset{ab.22.splatsel}{2.1\times10^{-5}}
\hdset{c.henon.10.0.hd}{6.1\times10^{-15}}
\hdset{c.henon.10.0.lp}{6.1\times10^{-15}}
\hdset{c.henon.10.0.ratio}{1.0}
\hdset{c.henon.10.0.smap}{7.2\times10^{-7}}
\hdset{c.henon.10.1.hd}{6.0\times10^{-15}}
\hdset{c.henon.10.1.lp}{6.0\times10^{-15}}
\hdset{c.henon.10.1.ratio}{1.0}
\hdset{c.henon.10.1.smap}{6.4\times10^{-7}}
\hdset{c.henon.10.2.hd}{6.1\times10^{-15}}
\hdset{c.henon.10.2.lp}{6.1\times10^{-15}}
\hdset{c.henon.10.2.ratio}{1.0}
\hdset{c.henon.10.2.smap}{7.2\times10^{-7}}
\hdset{c.henon.10.3.hd}{6.1\times10^{-15}}
\hdset{c.henon.10.3.lp}{6.1\times10^{-15}}
\hdset{c.henon.10.3.ratio}{1.0}
\hdset{c.henon.10.3.smap}{6.9\times10^{-7}}
\hdset{c.henon.10.4.hd}{6.0\times10^{-15}}
\hdset{c.henon.10.4.lp}{6.0\times10^{-15}}
\hdset{c.henon.10.4.ratio}{1.0}
\hdset{c.henon.10.4.smap}{7.5\times10^{-7}}
\hdset{c.henon.10.5.hd}{6.0\times10^{-15}}
\hdset{c.henon.10.5.lp}{6.0\times10^{-15}}
\hdset{c.henon.10.5.ratio}{1.0}
\hdset{c.henon.10.5.smap}{6.4\times10^{-7}}
\hdset{c.henon.20.0.hd}{6.1\times10^{-15}}
\hdset{c.henon.20.0.lp}{6.1\times10^{-15}}
\hdset{c.henon.20.0.ratio}{1.0}
\hdset{c.henon.20.0.smap}{6.7\times10^{-7}}
\hdset{c.henon.20.1.hd}{6.1\times10^{-15}}
\hdset{c.henon.20.1.lp}{6.2\times10^{-15}}
\hdset{c.henon.20.1.ratio}{1.0}
\hdset{c.henon.20.1.smap}{7.5\times10^{-7}}
\hdset{c.henon.20.2.hd}{6.1\times10^{-15}}
\hdset{c.henon.20.2.lp}{6.3\times10^{-15}}
\hdset{c.henon.20.2.ratio}{1.0}
\hdset{c.henon.20.2.smap}{8.7\times10^{-7}}
\hdset{c.henon.20.3.hd}{6.1\times10^{-15}}
\hdset{c.henon.20.3.lp}{6.1\times10^{-15}}
\hdset{c.henon.20.3.ratio}{1.0}
\hdset{c.henon.20.3.smap}{1.0\times10^{-6}}
\hdset{c.henon.20.4.hd}{6.1\times10^{-15}}
\hdset{c.henon.20.4.lp}{6.1\times10^{-15}}
\hdset{c.henon.20.4.ratio}{1.0}
\hdset{c.henon.20.4.smap}{8.1\times10^{-7}}
\hdset{c.henon.20.5.hd}{6.0\times10^{-15}}
\hdset{c.henon.20.5.lp}{6.0\times10^{-15}}
\hdset{c.henon.20.5.ratio}{1.0}
\hdset{c.henon.20.5.smap}{8.2\times10^{-7}}
\hdset{c.henon.5.0.hd}{6.0\times10^{-15}}
\hdset{c.henon.5.0.lp}{6.1\times10^{-15}}
\hdset{c.henon.5.0.ratio}{1.0}
\hdset{c.henon.5.0.smap}{6.9\times10^{-7}}
\hdset{c.henon.5.1.hd}{6.1\times10^{-15}}
\hdset{c.henon.5.1.lp}{6.1\times10^{-15}}
\hdset{c.henon.5.1.ratio}{1.0}
\hdset{c.henon.5.1.smap}{1.1\times10^{-6}}
\hdset{c.henon.5.2.hd}{6.0\times10^{-15}}
\hdset{c.henon.5.2.lp}{6.0\times10^{-15}}
\hdset{c.henon.5.2.ratio}{1.0}
\hdset{c.henon.5.2.smap}{8.9\times10^{-7}}
\hdset{c.henon.5.3.hd}{6.1\times10^{-15}}
\hdset{c.henon.5.3.lp}{6.1\times10^{-15}}
\hdset{c.henon.5.3.ratio}{1.0}
\hdset{c.henon.5.3.smap}{1.1\times10^{-6}}
\hdset{c.henon.5.4.hd}{6.0\times10^{-15}}
\hdset{c.henon.5.4.lp}{6.0\times10^{-15}}
\hdset{c.henon.5.4.ratio}{1.0}
\hdset{c.henon.5.4.smap}{1.1\times10^{-6}}
\hdset{c.henon.5.5.hd}{6.1\times10^{-15}}
\hdset{c.henon.5.5.lp}{6.1\times10^{-15}}
\hdset{c.henon.5.5.ratio}{1.0}
\hdset{c.henon.5.5.smap}{1.7\times10^{-6}}
\hdset{c.lozi.10.0.hd}{1.4\times10^{-15}}
\hdset{c.lozi.10.0.lp}{1.1\times10^{-6}}
\hdset{c.lozi.10.0.ratio}{8.2\times10^{8}}
\hdset{c.lozi.10.0.smap}{1.3\times10^{-6}}
\hdset{c.lozi.10.1.hd}{1.5\times10^{-15}}
\hdset{c.lozi.10.1.lp}{3.7\times10^{-6}}
\hdset{c.lozi.10.1.ratio}{2.4\times10^{9}}
\hdset{c.lozi.10.1.smap}{6.1\times10^{-6}}
\hdset{c.lozi.10.2.hd}{3.1\times10^{-8}}
\hdset{c.lozi.10.2.lp}{3.6\times10^{-6}}
\hdset{c.lozi.10.2.ratio}{7.1\times10^{1}}
\hdset{c.lozi.10.2.smap}{2.2\times10^{-6}}
\hdset{c.lozi.10.3.hd}{1.0\times10^{-15}}
\hdset{c.lozi.10.3.lp}{1.5\times10^{-6}}
\hdset{c.lozi.10.3.ratio}{1.5\times10^{9}}
\hdset{c.lozi.10.3.smap}{2.2\times10^{-6}}
\hdset{c.lozi.10.4.hd}{8.6\times10^{-16}}
\hdset{c.lozi.10.4.lp}{2.3\times10^{-6}}
\hdset{c.lozi.10.4.ratio}{2.0\times10^{9}}
\hdset{c.lozi.10.4.smap}{1.7\times10^{-6}}
\hdset{c.lozi.10.5.hd}{1.2\times10^{-8}}
\hdset{c.lozi.10.5.lp}{4.1\times10^{-6}}
\hdset{c.lozi.10.5.ratio}{2.3\times10^{2}}
\hdset{c.lozi.10.5.smap}{2.8\times10^{-6}}
\hdset{c.lozi.20.0.hd}{4.8\times10^{-15}}
\hdset{c.lozi.20.0.lp}{2.1\times10^{-6}}
\hdset{c.lozi.20.0.ratio}{4.3\times10^{8}}
\hdset{c.lozi.20.0.smap}{3.4\times10^{-6}}
\hdset{c.lozi.20.1.hd}{1.5\times10^{-15}}
\hdset{c.lozi.20.1.lp}{4.0\times10^{-6}}
\hdset{c.lozi.20.1.ratio}{2.7\times10^{9}}
\hdset{c.lozi.20.1.smap}{4.6\times10^{-6}}
\hdset{c.lozi.20.2.hd}{1.0\times10^{-15}}
\hdset{c.lozi.20.2.lp}{2.1\times10^{-5}}
\hdset{c.lozi.20.2.ratio}{6.1\times10^{9}}
\hdset{c.lozi.20.2.smap}{6.2\times10^{-6}}
\hdset{c.lozi.20.3.hd}{3.5\times10^{-9}}
\hdset{c.lozi.20.3.lp}{4.2\times10^{-6}}
\hdset{c.lozi.20.3.ratio}{8.8\times10^{2}}
\hdset{c.lozi.20.3.smap}{3.1\times10^{-6}}
\hdset{c.lozi.20.4.hd}{7.4\times10^{-9}}
\hdset{c.lozi.20.4.lp}{5.1\times10^{-6}}
\hdset{c.lozi.20.4.ratio}{4.0\times10^{2}}
\hdset{c.lozi.20.4.smap}{3.0\times10^{-6}}
\hdset{c.lozi.20.5.hd}{2.1\times10^{-11}}
\hdset{c.lozi.20.5.lp}{3.4\times10^{-5}}
\hdset{c.lozi.20.5.ratio}{1.2\times10^{5}}
\hdset{c.lozi.20.5.smap}{2.5\times10^{-6}}
\hdset{c.lozi.5.0.hd}{1.7\times10^{-12}}
\hdset{c.lozi.5.0.lp}{1.8\times10^{-6}}
\hdset{c.lozi.5.0.ratio}{1.1\times10^{6}}
\hdset{c.lozi.5.0.smap}{4.2\times10^{-6}}
\hdset{c.lozi.5.1.hd}{1.4\times10^{-10}}
\hdset{c.lozi.5.1.lp}{1.7\times10^{-6}}
\hdset{c.lozi.5.1.ratio}{1.2\times10^{4}}
\hdset{c.lozi.5.1.smap}{2.0\times10^{-6}}
\hdset{c.lozi.5.2.hd}{4.2\times10^{-14}}
\hdset{c.lozi.5.2.lp}{1.1\times10^{-5}}
\hdset{c.lozi.5.2.ratio}{2.8\times10^{7}}
\hdset{c.lozi.5.2.smap}{1.2\times10^{-6}}
\hdset{c.lozi.5.3.hd}{1.1\times10^{-15}}
\hdset{c.lozi.5.3.lp}{2.2\times10^{-6}}
\hdset{c.lozi.5.3.ratio}{1.2\times10^{9}}
\hdset{c.lozi.5.3.smap}{1.4\times10^{-6}}
\hdset{c.lozi.5.4.hd}{2.5\times10^{-7}}
\hdset{c.lozi.5.4.lp}{2.8\times10^{-6}}
\hdset{c.lozi.5.4.ratio}{1.0\times10^{1}}
\hdset{c.lozi.5.4.smap}{2.6\times10^{-6}}
\hdset{c.lozi.5.5.hd}{9.6\times10^{-16}}
\hdset{c.lozi.5.5.lp}{1.4\times10^{-6}}
\hdset{c.lozi.5.5.ratio}{1.4\times10^{9}}
\hdset{c.lozi.5.5.smap}{1.6\times10^{-6}}
\hdset{cml.backfit}{1.8\times10^{-9}}
\hdset{cml.compact}{3.0\times10^{-5}}
\hdset{cml.exact}{2.7\times10^{-15}}
\hdset{cml.fitmin}{22}
\hdset{cml.hd}{3.9\times10^{-11}}
\hdset{cml.lp}{2.0\times10^{-6}}
\hdset{cml.lp.rows}{450\,000}
\hdset{cml.polyfull}{1.6\times10^{-2}}
\hdset{cml.polystencil}{1.4\times10^{-3}}
\hdset{cml.ratio}{5\times10^{4}}
\hdset{cml.rows}{200\,000}
\hdset{cml.sweeps}{8}
\hdset{conf.henon.tie.max}{1.00}
\hdset{conf.ics.max}{5}
\hdset{conf.lags.ok}{36}
\hdset{conf.lozi.floor}{7}
\hdset{conf.lozi.n}{15}
\hdset{conf.lozi.offmin}{4\times10^{-14}}
\hdset{conf.lozi.ratio.max}{6\times10^{9}}
\hdset{conf.lozi.ratio.median}{3\times10^{7}}
\hdset{conf.lozi.ratio.min}{1\times10^{1}}
\hdset{conf.lozi.worst}{3\times10^{-7}}
\hdset{conf.rows}{36}
\hdset{conf.units}{30}
\hdset{csm.0.hd}{5.0\times10^{-8}}
\hdset{csm.0.inputs}{$\theta_{i-1}(t)$, $\theta_i(t)$, $\theta_{i+1}(t)$, $\theta_i(t-1)$}
\hdset{csm.0.lp}{1.0\times10^{-5}}
\hdset{csm.0.ratio}{2\times10^{2}}
\hdset{csm.0.vpt.exact}{12.7}
\hdset{csm.0.vpt.hd}{6.3}
\hdset{csm.0.vpt.lp}{3.7}
\hdset{csm.1.hd}{3.9\times10^{-8}}
\hdset{csm.1.inputs}{$\theta_{i-1}(t)$, $\theta_i(t)$, $\theta_{i+1}(t)$, $\theta_i(t-1)$}
\hdset{csm.1.lp}{1.0\times10^{-5}}
\hdset{csm.1.ratio}{3\times10^{2}}
\hdset{csm.1.vpt.exact}{13.0}
\hdset{csm.1.vpt.hd}{6.3}
\hdset{csm.1.vpt.lp}{3.6}
\hdset{csm.2.hd}{3.2\times10^{-8}}
\hdset{csm.2.inputs}{$\theta_{i-1}(t)$, $\theta_i(t)$, $\theta_{i+1}(t)$, $\theta_i(t-1)$}
\hdset{csm.2.lp}{1.0\times10^{-5}}
\hdset{csm.2.ratio}{3\times10^{2}}
\hdset{csm.2.vpt.exact}{13.1}
\hdset{csm.2.vpt.hd}{6.6}
\hdset{csm.2.vpt.lp}{3.6}
\hdset{esn.32.1.1000}{6.9\times10^{-3}}
\hdset{esn.32.1.300}{1.3\times10^{-2}}
\hdset{fl.ks.exact}{1.4\times10^{-15}}
\hdset{fl.ks.exact.vpt}{12.5}
\hdset{fl.ks.hdcgs}{1.6\times10^{-8}}
\hdset{fl.ks.hdcgs.vpt}{0.0}
\hdset{fl.ks.lpsel}{4.7\times10^{-7}}
\hdset{fl.ks.lpsel.vpt}{0.1}
\hdset{fl.ks.ngrclocal}{1.6\times10^{-8}}
\hdset{fl.ks.ngrclocal.vpt}{0.0}
\hdset{fl.l96.exact}{2.4\times10^{-14}}
\hdset{fl.l96.exact.vpt}{13.9}
\hdset{fl.l96.hdcgs}{4.3\times10^{-11}}
\hdset{fl.l96.hdcgs.vpt}{8.7}
\hdset{fl.l96.lpsel}{1.9\times10^{-5}}
\hdset{fl.l96.lpsel.vpt}{1.3}
\hdset{fl.l96.ngrclocal}{4.3\times10^{-11}}
\hdset{fl.l96.ngrclocal.vpt}{8.7}
\hdset{g.10.exactval}{5}
\hdset{g.10.hidden}{2}
\hdset{g.10.n}{8}
\hdset{g.10.worsthidden}{6.1\times10^{-7}}
\hdset{g.20.exactval}{3}
\hdset{g.20.hidden}{1}
\hdset{g.20.n}{8}
\hdset{g.20.worsthidden}{1.5\times10^{-6}}
\hdset{h.henon.100.1.five}{6.0\times10^{-15}}
\hdset{h.henon.100.1.hd}{6.0\times10^{-15}}
\hdset{h.henon.100.2.five}{6.0\times10^{-15}}
\hdset{h.henon.100.2.hd}{6.1\times10^{-15}}
\hdset{h.henon.100.3.five}{6.0\times10^{-15}}
\hdset{h.henon.100.3.hd}{6.0\times10^{-15}}
\hdset{h.henon.200.1.five}{5.9\times10^{-15}}
\hdset{h.henon.200.1.hd}{6.0\times10^{-15}}
\hdset{h.henon.200.2.five}{6.1\times10^{-15}}
\hdset{h.henon.200.2.hd}{6.0\times10^{-15}}
\hdset{h.henon.200.3.five}{5.9\times10^{-15}}
\hdset{h.henon.200.3.hd}{6.0\times10^{-15}}
\hdset{h.henon.50.1.five}{6.0\times10^{-15}}
\hdset{h.henon.50.1.hd}{6.1\times10^{-15}}
\hdset{h.henon.50.2.five}{6.1\times10^{-15}}
\hdset{h.henon.50.2.hd}{6.1\times10^{-15}}
\hdset{h.henon.50.3.five}{5.9\times10^{-15}}
\hdset{h.henon.50.3.hd}{6.0\times10^{-15}}
\hdset{h.lags.ok}{18}
\hdset{h.lozi.100.1.five}{1.8\times10^{-14}}
\hdset{h.lozi.100.1.hd}{4.2\times10^{-9}}
\hdset{h.lozi.100.2.five}{6.3\times10^{-15}}
\hdset{h.lozi.100.2.hd}{1.4\times10^{-15}}
\hdset{h.lozi.100.3.five}{3.4\times10^{-15}}
\hdset{h.lozi.100.3.hd}{8.7\times10^{-16}}
\hdset{h.lozi.200.1.five}{1.6\times10^{-7}}
\hdset{h.lozi.200.1.hd}{1.4\times10^{-8}}
\hdset{h.lozi.200.2.five}{3.9\times10^{-15}}
\hdset{h.lozi.200.2.hd}{3.4\times10^{-10}}
\hdset{h.lozi.200.3.five}{4.7\times10^{-15}}
\hdset{h.lozi.200.3.hd}{1.1\times10^{-15}}
\hdset{h.lozi.50.1.five}{5.1\times10^{-15}}
\hdset{h.lozi.50.1.hd}{2.5\times10^{-15}}
\hdset{h.lozi.50.2.five}{5.0\times10^{-15}}
\hdset{h.lozi.50.2.hd}{1.2\times10^{-15}}
\hdset{h.lozi.50.3.five}{3.8\times10^{-15}}
\hdset{h.lozi.50.3.hd}{1.0\times10^{-15}}
\hdset{h.lozi.floor}{5}
\hdset{h.lozi.n}{9}
\hdset{h.lozi.ratio.max}{2\times10^{9}}
\hdset{h.lozi.ratio.min}{2\times10^{2}}
\hdset{h.lozi.worst}{1\times10^{-8}}
\hdset{h.rows}{18}
\hdset{l.henon.10.10000.exact}{6.1\times10^{-15}}
\hdset{l.henon.10.10000.lp}{1.1}
\hdset{l.henon.10.10000.oracle}{6.1\times10^{-15}}
\hdset{l.henon.10.10000.poly}{6.1\times10^{-15}}
\hdset{l.henon.10.10000.select}{6.1\times10^{-15}}
\hdset{l.henon.10.10000.smap}{1.1}
\hdset{l.lozi.10.10000.exact}{8.2\times10^{-16}}
\hdset{l.lozi.10.10000.lp}{2.6\times10^{-1}}
\hdset{l.lozi.10.10000.lpsel}{1.1\times10^{-6}}
\hdset{l.lozi.10.10000.opg}{2.3\times10^{-1}}
\hdset{l.lozi.10.10000.oracle}{3.5\times10^{-6}}
\hdset{l.lozi.10.10000.poly}{4.8\times10^{-3}}
\hdset{l.lozi.10.10000.select}{3.5\times10^{-6}}
\hdset{l.lozi.10.10000.selectg}{2.6\times10^{-6}}
\hdset{l.lozi.10.10000.selectk}{2.6\times10^{-6}}
\hdset{l.lozi.10.10000.selectkm}{1.3\times10^{-6}}
\hdset{l.lozi.10.10000.selectkp}{2.5\times10^{-14}}
\hdset{l.lozi.10.10000.smap}{2.6\times10^{-1}}
\hdset{l.lozi.10.10000.smapsel}{1.3\times10^{-6}}
\hdset{l.lozi.10.10000.v1}{6.4\times10^{-3}}
\hdset{l.lozi.10.100000.exact}{8.2\times10^{-16}}
\hdset{l.lozi.10.100000.lpsel}{4.3\times10^{-8}}
\hdset{l.lozi.10.100000.select}{1.7\times10^{-7}}
\hdset{l.lozi.10.100000.selectk}{4.7\times10^{-10}}
\hdset{l.lozi.10.100000.smapsel}{9.3\times10^{-8}}
\hdset{l.lozi.20.10000.exact}{8.1\times10^{-16}}
\hdset{l.lozi.20.10000.lp}{2.6\times10^{-1}}
\hdset{l.lozi.20.10000.lpsel}{2.1\times10^{-6}}
\hdset{l.lozi.20.10000.opg}{1.1\times10^{-2}}
\hdset{l.lozi.20.10000.oracle}{1.1\times10^{-5}}
\hdset{l.lozi.20.10000.poly}{1.0\times10^{-2}}
\hdset{l.lozi.20.10000.select}{1.1\times10^{-5}}
\hdset{l.lozi.20.10000.selectk}{8.9\times10^{-6}}
\hdset{l.lozi.20.10000.selectkm}{8.4\times10^{-6}}
\hdset{l.lozi.20.10000.selectkp}{8.9\times10^{-6}}
\hdset{l.lozi.20.10000.smap}{2.6\times10^{-1}}
\hdset{l.lozi.20.10000.smapsel}{3.4\times10^{-6}}
\hdset{l.lozi.20.10000.v1}{2.6\times10^{-1}}
\hdset{l.lozi.20.100000.exact}{8.1\times10^{-16}}
\hdset{l.lozi.20.100000.lpsel}{6.2\times10^{-8}}
\hdset{l.lozi.20.100000.select}{2.1\times10^{-7}}
\hdset{l.lozi.20.100000.selectk}{1.1\times10^{-15}}
\hdset{l.lozi.20.100000.smapsel}{8.2\times10^{-8}}
\hdset{l.lozi.5.10000.exact}{8.2\times10^{-16}}
\hdset{l.lozi.5.10000.lp}{5.5\times10^{-4}}
\hdset{l.lozi.5.10000.lpsel}{1.8\times10^{-6}}
\hdset{l.lozi.5.10000.opg}{2.1\times10^{-1}}
\hdset{l.lozi.5.10000.oracle}{2.7\times10^{-6}}
\hdset{l.lozi.5.10000.poly}{1.2\times10^{-2}}
\hdset{l.lozi.5.10000.select}{2.7\times10^{-6}}
\hdset{l.lozi.5.10000.selectg}{1.0\times10^{-8}}
\hdset{l.lozi.5.10000.selectk}{1.0\times10^{-8}}
\hdset{l.lozi.5.10000.selectkm}{3.5\times10^{-10}}
\hdset{l.lozi.5.10000.smap}{7.6\times10^{-4}}
\hdset{l.lozi.5.10000.smapsel}{4.2\times10^{-6}}
\hdset{l.lozi.5.10000.v1}{4.3\times10^{-4}}
\hdset{lat.32.1.hd}{3.7\times10^{-11}}
\hdset{lat.32.1.local}{4.5\times10^{-6}}
\hdset{lat.32.1.ratio}{1\times10^{5}}
\hdset{lat.32.1.vpt.better}{40}
\hdset{lat.32.1.vpt.exact}{12.9}
\hdset{lat.32.1.vpt.hd}{9.2}
\hdset{lat.32.1.vpt.local}{4.0}
\hdset{lat.32.1.vpt.n}{40}
\hdset{lat.32.2.hd}{4.8\times10^{-11}}
\hdset{lat.32.2.local}{4.5\times10^{-6}}
\hdset{lat.32.2.ratio}{1\times10^{5}}
\hdset{lat.32.2.vpt.better}{40}
\hdset{lat.32.2.vpt.exact}{12.7}
\hdset{lat.32.2.vpt.hd}{9.2}
\hdset{lat.32.2.vpt.local}{3.6}
\hdset{lat.32.2.vpt.n}{40}
\hdset{lat.64.1.hd}{3.6\times10^{-11}}
\hdset{lat.64.1.local}{6.4\times10^{-6}}
\hdset{lat.64.1.ratio}{2\times10^{5}}
\hdset{lat.64.1.vpt.better}{40}
\hdset{lat.64.1.vpt.exact}{12.0}
\hdset{lat.64.1.vpt.hd}{8.3}
\hdset{lat.64.1.vpt.local}{3.4}
\hdset{lat.64.1.vpt.n}{40}
\hdset{m.10.all.k}{12}
\hdset{m.10.all.test}{1.9\times10^{-15}}
\hdset{m.10.all.val}{1.3\times10^{-15}}
\hdset{m.10.kept.k}{5}
\hdset{m.10.kept.test}{1.4\times10^{-15}}
\hdset{m.10.kept.val}{9.6\times10^{-16}}
\hdset{m.10.single.k}{1}
\hdset{m.10.single.test}{3.0\times10^{-15}}
\hdset{m.10.single.val}{2.6\times10^{-15}}
\hdset{m.20.all.k}{12}
\hdset{m.20.all.test}{5.5\times10^{-8}}
\hdset{m.20.all.val}{3.6\times10^{-13}}
\hdset{m.20.kept.k}{5}
\hdset{m.20.kept.test}{4.8\times10^{-15}}
\hdset{m.20.kept.val}{9.9\times10^{-16}}
\hdset{m.20.single.k}{1}
\hdset{m.20.single.test}{5.5\times10^{-8}}
\hdset{m.20.single.val}{1.5\times10^{-15}}
\hdset{mg.n}{6}
\hdset{mg.ratio.max}{7\times10^{2}}
\hdset{mg.ratio.min}{1.1}
\hdset{mg.wins}{6}
\hdset{mlp.henon.20.1}{2.3\times10^{-7}}
\hdset{mlp.henon.20.1.ratio}{4\times10^{7}}
\hdset{mlp.lozi.10.1}{6.2\times10^{-7}}
\hdset{mlp.lozi.10.1.ratio}{4\times10^{8}}
\hdset{mlp.lozi.10.2}{5.2\times10^{-7}}
\hdset{mlp.lozi.10.2.ratio}{2\times10^{1}}
\hdset{mlp.lozi.20.1}{9.3\times10^{-7}}
\hdset{mlp.lozi.20.1.ratio}{6\times10^{8}}
\hdset{mlp.lozi.20.2}{3.1\times10^{-7}}
\hdset{mlp.lozi.20.2.ratio}{3\times10^{8}}
\hdset{p.std1.2.0.floor}{7.5\times10^{-14}}
\hdset{p.std1.2.0.floor5}{8.6\times10^{-12}}
\hdset{p.std1.2.0.raw.hdcgsv0}{2.3\times10^{-1}}
\hdset{p.std1.2.0.raw.hdcgsv0.five}{1.5}
\hdset{p.std1.2.0.raw.lpsel}{1.3\times10^{-1}}
\hdset{p.std1.2.0.raw.lpsel.five}{9.5\times10^{-1}}
\hdset{p.std1.2.0.raw.smapsel}{1.2\times10^{-1}}
\hdset{p.std1.2.0.raw.smapsel.five}{8.4\times10^{-1}}
\hdset{p.std1.2.0.unwrap.hdcgsv0}{2.1\times10^{-11}}
\hdset{p.std1.2.0.unwrap.hdcgsv0.five}{4.8\times10^{-10}}
\hdset{p.std1.2.0.unwrap.lpsel}{4.6\times10^{-6}}
\hdset{p.std1.2.0.unwrap.lpsel.five}{2.2\times10^{-4}}
\hdset{p.std1.2.0.unwrap.smapsel}{1.6\times10^{-5}}
\hdset{p.std1.2.0.unwrap.smapsel.five}{3.6\times10^{-4}}
\hdset{p.std1.2.1.floor}{7.4\times10^{-14}}
\hdset{p.std1.2.1.floor5}{8.3\times10^{-12}}
\hdset{p.std1.2.1.raw.hdcgsv0}{1.5\times10^{-1}}
\hdset{p.std1.2.1.raw.hdcgsv0.five}{1.1}
\hdset{p.std1.2.1.raw.lpsel}{1.5\times10^{-1}}
\hdset{p.std1.2.1.raw.lpsel.five}{2.6}
\hdset{p.std1.2.1.raw.smapsel}{1.5\times10^{-1}}
\hdset{p.std1.2.1.raw.smapsel.five}{8.6\times10^{-1}}
\hdset{p.std1.2.1.unwrap.hdcgsv0}{7.4\times10^{-12}}
\hdset{p.std1.2.1.unwrap.hdcgsv0.five}{1.4\times10^{-9}}
\hdset{p.std1.2.1.unwrap.lpsel}{5.3\times10^{-9}}
\hdset{p.std1.2.1.unwrap.lpsel.five}{4.0\times10^{-7}}
\hdset{p.std1.2.1.unwrap.smapsel}{8.4\times10^{-7}}
\hdset{p.std1.2.1.unwrap.smapsel.five}{1.2\times10^{-4}}
\hdset{p.std1.2.2.floor}{7.5\times10^{-14}}
\hdset{p.std1.2.2.floor5}{6.5\times10^{-12}}
\hdset{p.std1.2.2.raw.hdcgsv0}{1.8\times10^{-1}}
\hdset{p.std1.2.2.raw.hdcgsv0.five}{1.2}
\hdset{p.std1.2.2.raw.lpsel}{1.7\times10^{-1}}
\hdset{p.std1.2.2.raw.lpsel.five}{2.2}
\hdset{p.std1.2.2.raw.smapsel}{1.3\times10^{-1}}
\hdset{p.std1.2.2.raw.smapsel.five}{8.4\times10^{-1}}
\hdset{p.std1.2.2.unwrap.hdcgsv0}{8.6\times10^{-12}}
\hdset{p.std1.2.2.unwrap.hdcgsv0.five}{1.1\times10^{-9}}
\hdset{p.std1.2.2.unwrap.lpsel}{4.8\times10^{-9}}
\hdset{p.std1.2.2.unwrap.lpsel.five}{7.7\times10^{-7}}
\hdset{p.std1.2.2.unwrap.smapsel}{6.2\times10^{-7}}
\hdset{p.std1.2.2.unwrap.smapsel.five}{1.4\times10^{-4}}
\hdset{p.std2.0.floor}{9.2\times10^{-14}}
\hdset{p.std2.0.floor5}{4.1\times10^{-11}}
\hdset{p.std2.0.raw.hdcgsv0}{1.6\times10^{-1}}
\hdset{p.std2.0.raw.hdcgsv0.five}{1.2}
\hdset{p.std2.0.raw.lpsel}{1.5\times10^{-1}}
\hdset{p.std2.0.raw.lpsel.five}{2.0}
\hdset{p.std2.0.raw.smapsel}{1.4\times10^{-1}}
\hdset{p.std2.0.raw.smapsel.five}{9.8\times10^{-1}}
\hdset{p.std2.0.unwrap.hdcgsv0}{5.9\times10^{-12}}
\hdset{p.std2.0.unwrap.hdcgsv0.five}{4.2\times10^{-9}}
\hdset{p.std2.0.unwrap.lpsel}{1.6\times10^{-9}}
\hdset{p.std2.0.unwrap.lpsel.five}{1.3\times10^{-6}}
\hdset{p.std2.0.unwrap.smapsel}{8.6\times10^{-7}}
\hdset{p.std2.0.unwrap.smapsel.five}{7.2\times10^{-4}}
\hdset{p.std2.1.floor}{9.3\times10^{-14}}
\hdset{p.std2.1.floor5}{3.8\times10^{-11}}
\hdset{p.std2.1.raw.hdcgsv0}{1.5\times10^{-1}}
\hdset{p.std2.1.raw.hdcgsv0.five}{1.2}
\hdset{p.std2.1.raw.lpsel}{1.5\times10^{-1}}
\hdset{p.std2.1.raw.lpsel.five}{1.8}
\hdset{p.std2.1.raw.smapsel}{7.4\times10^{-2}}
\hdset{p.std2.1.raw.smapsel.five}{8.1\times10^{-1}}
\hdset{p.std2.1.unwrap.hdcgsv0}{1.3\times10^{-11}}
\hdset{p.std2.1.unwrap.hdcgsv0.five}{4.4\times10^{-9}}
\hdset{p.std2.1.unwrap.lpsel}{2.6\times10^{-9}}
\hdset{p.std2.1.unwrap.lpsel.five}{1.1\times10^{-6}}
\hdset{p.std2.1.unwrap.smapsel}{8.4\times10^{-7}}
\hdset{p.std2.1.unwrap.smapsel.five}{6.6\times10^{-4}}
\hdset{p.std2.2.floor}{9.0\times10^{-14}}
\hdset{p.std2.2.floor5}{4.0\times10^{-11}}
\hdset{p.std2.2.raw.hdcgsv0}{1.3\times10^{-1}}
\hdset{p.std2.2.raw.hdcgsv0.five}{1.0}
\hdset{p.std2.2.raw.lpsel}{1.6\times10^{-1}}
\hdset{p.std2.2.raw.lpsel.five}{1.8}
\hdset{p.std2.2.raw.smapsel}{1.3\times10^{-1}}
\hdset{p.std2.2.raw.smapsel.five}{8.3\times10^{-1}}
\hdset{p.std2.2.unwrap.hdcgsv0}{4.2\times10^{-11}}
\hdset{p.std2.2.unwrap.hdcgsv0.five}{5.2\times10^{-9}}
\hdset{p.std2.2.unwrap.lpsel}{9.0\times10^{-7}}
\hdset{p.std2.2.unwrap.lpsel.five}{2.6\times10^{-5}}
\hdset{p.std2.2.unwrap.smapsel}{3.6\times10^{-5}}
\hdset{p.std2.2.unwrap.smapsel.five}{9.6\times10^{-4}}
\hdset{p.std6.0.floor}{2.2\times10^{-13}}
\hdset{p.std6.0.floor5}{5.2\times10^{-8}}
\hdset{p.std6.0.raw.hdcgsv0}{4.5\times10^{-1}}
\hdset{p.std6.0.raw.hdcgsv0.five}{3.1}
\hdset{p.std6.0.raw.lpsel}{2.1\times10^{-1}}
\hdset{p.std6.0.raw.lpsel.five}{3.0}
\hdset{p.std6.0.raw.smapsel}{2.0\times10^{-1}}
\hdset{p.std6.0.raw.smapsel.five}{2.4}
\hdset{p.std6.0.unwrap.hdcgsv0}{6.7\times10^{-11}}
\hdset{p.std6.0.unwrap.hdcgsv0.five}{2.0\times10^{-5}}
\hdset{p.std6.0.unwrap.lpsel}{2.1\times10^{-8}}
\hdset{p.std6.0.unwrap.lpsel.five}{4.1\times10^{-3}}
\hdset{p.std6.0.unwrap.smapsel}{1.2\times10^{-5}}
\hdset{p.std6.0.unwrap.smapsel.five}{5.7\times10^{-1}}
\hdset{p.std6.1.floor}{2.1\times10^{-13}}
\hdset{p.std6.1.floor5}{5.3\times10^{-8}}
\hdset{p.std6.1.raw.hdcgsv0}{3.8\times10^{-1}}
\hdset{p.std6.1.raw.hdcgsv0.five}{3.1}
\hdset{p.std6.1.raw.lpsel}{2.5\times10^{-1}}
\hdset{p.std6.1.raw.lpsel.five}{2.9}
\hdset{p.std6.1.raw.smapsel}{1.9\times10^{-1}}
\hdset{p.std6.1.raw.smapsel.five}{2.5}
\hdset{p.std6.1.unwrap.hdcgsv0}{7.3\times10^{-11}}
\hdset{p.std6.1.unwrap.hdcgsv0.five}{1.7\times10^{-5}}
\hdset{p.std6.1.unwrap.lpsel}{6.8\times10^{-8}}
\hdset{p.std6.1.unwrap.lpsel.five}{5.1\times10^{-3}}
\hdset{p.std6.1.unwrap.smapsel}{1.2\times10^{-5}}
\hdset{p.std6.1.unwrap.smapsel.five}{5.7\times10^{-1}}
\hdset{p.std6.2.floor}{2.1\times10^{-13}}
\hdset{p.std6.2.floor5}{5.1\times10^{-8}}
\hdset{p.std6.2.raw.hdcgsv0}{3.6\times10^{-1}}
\hdset{p.std6.2.raw.hdcgsv0.five}{3.0}
\hdset{p.std6.2.raw.lpsel}{2.4\times10^{-1}}
\hdset{p.std6.2.raw.lpsel.five}{2.9}
\hdset{p.std6.2.raw.smapsel}{2.2\times10^{-1}}
\hdset{p.std6.2.raw.smapsel.five}{2.4}
\hdset{p.std6.2.unwrap.hdcgsv0}{6.1\times10^{-11}}
\hdset{p.std6.2.unwrap.hdcgsv0.five}{1.6\times10^{-5}}
\hdset{p.std6.2.unwrap.lpsel}{2.3\times10^{-8}}
\hdset{p.std6.2.unwrap.lpsel.five}{6.6\times10^{-3}}
\hdset{p.std6.2.unwrap.smapsel}{1.2\times10^{-5}}
\hdset{p.std6.2.unwrap.smapsel.five}{5.8\times10^{-1}}
\hdset{p4.std2.hd}{2.2\times10^{-4}}
\hdset{p4.std2.lp}{1.2\times10^{-3}}
\hdset{pconf.lags.ok}{9}
\hdset{pconf.n}{6}
\hdset{pconf.ratio.max}{2\times10^{4}}
\hdset{pconf.ratio.median}{6\times10^{2}}
\hdset{pconf.ratio.min}{2\times10^{2}}
\hdset{pconf.rows}{9}
\hdset{pfloor.max}{467}
\hdset{pfloor.min}{64}
\hdset{s.10.1000.hdcgsv0}{1.2\times10^{-8}}
\hdset{s.10.1000.lpsel}{4.1\times10^{-5}}
\hdset{s.10.1000.smapsel}{3.0\times10^{-5}}
\hdset{s.10.10000.hdcgsv0}{1.4\times10^{-15}}
\hdset{s.10.10000.lpsel}{1.1\times10^{-6}}
\hdset{s.10.10000.smapsel}{1.3\times10^{-6}}
\hdset{s.10.100000.lpsel}{4.3\times10^{-8}}
\hdset{s.10.100000.smapsel}{9.3\times10^{-8}}
\hdset{s.10.3000.hdcgsv0}{2.9\times10^{-15}}
\hdset{s.10.3000.lpsel}{7.5\times10^{-5}}
\hdset{s.10.3000.smapsel}{1.2\times10^{-5}}
\hdset{s.10.30000.hdcgsv0}{1.1\times10^{-8}}
\hdset{s.10.30000.lpsel}{2.5\times10^{-7}}
\hdset{s.10.30000.smapsel}{2.6\times10^{-7}}
\hdset{s.10.300000.lpsel}{2.9\times10^{-8}}
\hdset{s.10.300000.smapsel}{1.1\times10^{-8}}
\hdset{s.ratio.1000}{3\times10^{3}}
\hdset{s.ratio.10000}{8\times10^{8}}
\hdset{s.ratio.3000}{4\times10^{9}}
\hdset{s.ratio.30000}{2\times10^{1}}
\hdset{s.slope.lpsel}{-1.65}
\hdset{s.slope.smapsel}{-1.44}

\hdset{rb.20.angle}{0.0135}
\hdset{rb.20.d2.max}{12.7}
\hdset{rb.20.d2.min}{12.4}
\hdset{rb.20.dky}{3\times10^{-7}}
\hdset{rb.20.dky.max}{8\times10^{-4}}
\hdset{rb.20.dlo}{5\times10^{-4}}
\hdset{rb.20.ky}{19.2184}
\hdset{rb.20.lyap}{1\times10^{-5}}
\hdset{rb.20.lyap.max}{1\times10^{-2}}
\hdset{rb.20.n}{10}
\hdset{rb.20.pos}{10}
\hdset{rb.20.share.max}{93}
\hdset{rb.20.share.min}{33}
\hdset{rb.5.angle}{0.0011}
\hdset{rb.5.d2.max}{3.9}
\hdset{rb.5.d2.min}{3.8}
\hdset{rb.5.dky}{8\times10^{-7}}
\hdset{rb.5.dky.max}{6\times10^{-4}}
\hdset{rb.5.dlo}{3\times10^{-4}}
\hdset{rb.5.ky}{4.2185}
\hdset{rb.5.lyap}{2\times10^{-4}}
\hdset{rb.5.lyap.max}{3\times10^{-3}}
\hdset{rb.5.n}{10}
\hdset{rb.5.pos}{10}
\hdset{rb.5.share.max}{95}
\hdset{rb.5.share.min}{45}
\hdset{v2.henon.10.med}{6.1\times10^{-15}}
\hdset{v2.henon.10.worst}{6.1\times10^{-15}}
\hdset{v2.henon.100.med}{6.1\times10^{-15}}
\hdset{v2.henon.100.worst}{6.1\times10^{-15}}
\hdset{v2.henon.20.med}{6.1\times10^{-15}}
\hdset{v2.henon.20.worst}{6.1\times10^{-15}}
\hdset{v2.henon.200.med}{6.1\times10^{-15}}
\hdset{v2.henon.200.worst}{6.1\times10^{-15}}
\hdset{v2.henon.5.med}{6.0\times10^{-15}}
\hdset{v2.henon.5.worst}{6.1\times10^{-15}}
\hdset{v2.henon.50.med}{6.0\times10^{-15}}
\hdset{v2.henon.50.worst}{6.0\times10^{-15}}
\hdset{v2.henon.floor}{18}
\hdset{v2.henon.n}{18}
\hdset{v2.lags.n}{36}
\hdset{v2.lags.ok}{36}
\hdset{v2.laser.ratio}{1.10}
\hdset{v2.lost.v0}{2}
\hdset{v2.lozi.10.med}{9.4\times10^{-16}}
\hdset{v2.lozi.10.worst}{9.7\times10^{-16}}
\hdset{v2.lozi.100.med}{1.1\times10^{-15}}
\hdset{v2.lozi.100.worst}{1.7\times10^{-15}}
\hdset{v2.lozi.20.med}{1.0\times10^{-15}}
\hdset{v2.lozi.20.worst}{1.1\times10^{-15}}
\hdset{v2.lozi.200.med}{2.7\times10^{-15}}
\hdset{v2.lozi.200.worst}{4.1\times10^{-15}}
\hdset{v2.lozi.5.med}{1.4\times10^{-15}}
\hdset{v2.lozi.5.worst}{1.4\times10^{-15}}
\hdset{v2.lozi.50.med}{1.1\times10^{-15}}
\hdset{v2.lozi.50.worst}{3.7\times10^{-15}}
\hdset{v2.lozi.floor}{15}
\hdset{v2.lozi.n}{18}
\hdset{v2.lozi.ratio.max}{4\times10^{9}}
\hdset{v2.lozi.ratio.min}{3\times10^{8}}
\hdset{v2.lozi.worst}{4.1\times10^{-15}}
\hdset{v2.mg.100.med}{1.4\times10^{-10}}
\hdset{v2.mg.100.worst}{3.7\times10^{-10}}
\hdset{v2.mg.30.med}{3.0\times10^{-12}}
\hdset{v2.mg.30.worst}{3.4\times10^{-12}}
\hdset{v2.mg.lp.best}{1\times10^{-10}}
\hdset{v2.mg.worst}{4\times10^{-10}}
\hdset{v2.nn.ratio.maps.min}{2\times10^{7}}
\hdset{v2.nn.ratio.max}{2\times10^{8}}
\hdset{v2.nn.ratio.min}{1\times10^{2}}
\hdset{v2.nn.units}{21}
\hdset{v2.nnsec.med}{8.6}
\hdset{v2.nnsec.n}{21}
\hdset{v2.noise.clean}{0}
\hdset{v2.noise.n}{8}
\hdset{v2.noise.wins}{2}
\hdset{v2.real.n}{4}
\hdset{v2.real.wins}{3}
\hdset{v2.sec.max}{135}
\hdset{v2.sec.med}{12}
\hdset{v2.units}{42}
\hdset{v2.wins}{40}
\hdset{v2.wins.base}{42}
\hdset{v2ab.20.fullwindowlp}{2.6\times10^{-1}}
\hdset{v2ab.20.hdcgsv0}{2.8\times10^{-9}}
\hdset{v2ab.20.hdcgsv2}{1.3\times10^{-15}}
\hdset{v2ab.20.hinged}{4.8\times10^{-6}}
\hdset{v2ab.20.hingedcap30}{2.3\times10^{-7}}
\hdset{v2ab.20.medianall}{2.9\times10^{-7}}
\hdset{v2ab.20.splatsel}{1.2\times10^{-5}}
\hdset{v2ab.21.fullwindowlp}{2.6\times10^{-1}}
\hdset{v2ab.21.hdcgsv0}{3.6\times10^{-15}}
\hdset{v2ab.21.hdcgsv2}{1.0\times10^{-15}}
\hdset{v2ab.21.hinged}{6.1\times10^{-6}}
\hdset{v2ab.21.hingedcap30}{1.1\times10^{-15}}
\hdset{v2ab.21.medianall}{4.2\times10^{-15}}
\hdset{v2ab.21.splatsel}{4.8\times10^{-6}}
\hdset{v2ab.22.fullwindowlp}{2.6\times10^{-1}}
\hdset{v2ab.22.hdcgsv0}{9.3\times10^{-16}}
\hdset{v2ab.22.hdcgsv2}{1.0\times10^{-15}}
\hdset{v2ab.22.hinged}{1.7\times10^{-8}}
\hdset{v2ab.22.hingedcap30}{4.0\times10^{-9}}
\hdset{v2ab.22.medianall}{9.9\times10^{-16}}
\hdset{v2ab.22.splatsel}{2.1\times10^{-5}}
\hdset{v2f.ks.3.exact}{12.4}
\hdset{v2f.ks.3.ngrc}{0.04}
\hdset{v2f.ks.3.sindy}{2.1}
\hdset{v2f.ks.3.v2}{12.0}
\hdset{v2f.ks.4.exact}{13.5}
\hdset{v2f.ks.4.ngrc}{0.04}
\hdset{v2f.ks.4.sindy}{1.6}
\hdset{v2f.ks.4.v2}{12.1}
\hdset{v2f.l96.3.exact}{12.6}
\hdset{v2f.l96.3.ngrc}{7.7}
\hdset{v2f.l96.3.sindy}{12.6}
\hdset{v2f.l96.3.v2}{11.7}
\hdset{v2f.l96.4.exact}{13.4}
\hdset{v2f.l96.4.ngrc}{7.9}
\hdset{v2f.l96.4.sindy}{12.9}
\hdset{v2f.l96.4.v2}{11.8}
\hdset{v2f.sabra.1.exact}{11.2}
\hdset{v2f.sabra.1.sindy}{5.8}
\hdset{v2f.sabra.1.v2}{3.6}
\hdset{v2f.sabra.1.zeta3.exact}{1.037}
\hdset{v2f.sabra.1.zeta3.v2}{1.027}
\hdset{v2f.sabra.1.zeta6.exact}{1.793}
\hdset{v2f.sabra.1.zeta6.v2}{1.793}
\hdset{v2f.sabra.2.exact}{13.4}
\hdset{v2f.sabra.2.sindy}{7.1}
\hdset{v2f.sabra.2.v2}{4.4}
\hdset{v2f.sabra.2.zeta3.exact}{1.046}
\hdset{v2f.sabra.2.zeta3.v2}{1.024}
\hdset{v2f.sabra.2.zeta6.exact}{1.846}
\hdset{v2f.sabra.2.zeta6.v2}{1.718}
\hdset{v2five.henon.10}{6.0\times10^{-15}}
\hdset{v2five.henon.100}{6.0\times10^{-15}}
\hdset{v2five.henon.20}{6.0\times10^{-15}}
\hdset{v2five.henon.200}{6.0\times10^{-15}}
\hdset{v2five.henon.5}{9.3\times10^{-15}}
\hdset{v2five.henon.50}{5.9\times10^{-15}}
\hdset{v2five.lozi.10}{3.8\times10^{-15}}
\hdset{v2five.lozi.100}{5.2\times10^{-15}}
\hdset{v2five.lozi.20}{3.8\times10^{-15}}
\hdset{v2five.lozi.200}{8.4\times10^{-15}}
\hdset{v2five.lozi.5}{6.4\times10^{-15}}
\hdset{v2five.lozi.50}{4.3\times10^{-15}}
\hdset{v2five.mg.100}{5.3\times10^{-9}}
\hdset{v2five.mg.30}{1.3\times10^{-10}}

\hdset{v3.flow.n}{6}
\hdset{v3.flow.wins}{6}
\hdset{v3.laser.ratio}{1.10}
\hdset{v3.maps.gate}{1}
\hdset{v3.maps.lozi.factor}{7\times10^{2}}
\hdset{v3.maps.mg.factor}{54}
\hdset{v3.maps.n}{7}
\hdset{v3.maps.wins}{7}
\hdset{v3.noise.below}{4}
\hdset{v3.noise.clean}{4}
\hdset{v3.noise.henon.gain.max}{25}
\hdset{v3.noise.henon.gain.min}{21}
\hdset{v3.noise.henon.max}{0.79}
\hdset{v3.noise.henon.min}{0.75}
\hdset{v3.noise.n}{16}
\hdset{v3.noise.ratio.max}{1.004}
\hdset{v3.noise.ratio.min}{0.75}
\hdset{v3.noise.v2wins}{11}
\hdset{v3.noise.wide}{14}
\hdset{v3.noise.wins}{16}
\hdset{v3.real.n}{4}
\hdset{v3.real.wins}{3}
\hdset{v3.total.n}{33}
\hdset{v3.total.wins}{32}
\hdset{v3f.ks.5.exact}{13.39}
\hdset{v3f.ks.5.sindy}{2.49}
\hdset{v3f.ks.5.v2}{12.08}
\hdset{v3f.ks.5.v3}{12.08}
\hdset{v3f.ks.6.exact}{12.66}
\hdset{v3f.ks.6.sindy}{0.41}
\hdset{v3f.ks.6.v2}{9.17}
\hdset{v3f.ks.6.v3}{9.17}
\hdset{v3f.l96.5.exact}{13.53}
\hdset{v3f.l96.5.sindy}{13.34}
\hdset{v3f.l96.5.v2}{12.09}
\hdset{v3f.l96.5.v3}{13.35}
\hdset{v3f.l96.6.exact}{12.40}
\hdset{v3f.l96.6.sindy}{12.29}
\hdset{v3f.l96.6.v2}{11.13}
\hdset{v3f.l96.6.v3}{12.45}
\hdset{v3f.sabra.5.exact}{14.60}
\hdset{v3f.sabra.5.kept}{65}
\hdset{v3f.sabra.5.sindy}{7.60}
\hdset{v3f.sabra.5.v2}{4.25}
\hdset{v3f.sabra.5.v3}{12.50}
\hdset{v3f.sabra.6.exact}{14.81}
\hdset{v3f.sabra.6.kept}{79}
\hdset{v3f.sabra.6.sindy}{7.41}
\hdset{v3f.sabra.6.v2}{4.78}
\hdset{v3f.sabra.6.v3}{12.27}

\hdset{e4.ks.5}{12.21}
\hdset{e4.ks.6}{9.11}
\hdset{e4.l96.local.terms.max}{6}
\hdset{e4.l96.local.terms.min}{4}
\hdset{e4.l96.max}{13.6}
\hdset{e4.l96.min}{12.3}
\hdset{e4.n}{14}
\hdset{e4.resv.ks.max}{5.0}
\hdset{e4.resv.ks.min}{4.5}
\hdset{e4.resv.l96.max}{5.3}
\hdset{e4.resv.l96.min}{4.8}
\hdset{e4.sabra.max}{12.8}
\hdset{e4.sabra.min}{11.8}
\hdset{e5.exact}{$8\times10^{-16}$}
\hdset{e5.found}{0}
\hdset{e5.med.3}{1.43}
\hdset{e5.med.4}{1.03}
\hdset{e5.med.5}{0.89}
\hdset{e5.n}{9}
\hdset{e5.v3.max}{$2\times10^{-3}$}
\hdset{e5.v3.min}{$3\times10^{-5}$}
\hdset{e5.wins}{7}
\hdset{esn.ks.5.nodes}{1000}
\hdset{esn.ks.5.other}{0.25}
\hdset{esn.ks.5.r}{4}
\hdset{esn.ks.5.vpt}{0.10}
\hdset{esn.ks.6.nodes}{1000}
\hdset{esn.ks.6.other}{0.22}
\hdset{esn.ks.6.r}{4}
\hdset{esn.ks.6.vpt}{0.09}
\hdset{esn.ks.max}{0.25}
\hdset{esn.l96.5.nodes}{1000}
\hdset{esn.l96.5.r}{2}
\hdset{esn.l96.5.vpt}{6.29}
\hdset{esn.l96.6.nodes}{1000}
\hdset{esn.l96.6.r}{2}
\hdset{esn.l96.6.vpt}{5.99}
\hdset{esn.l96.max}{6.29}
\hdset{esn.l96.min}{5.99}
\hdset{esn.n}{4}
\hdset{esn.wins}{0}
\hdset{gcm.expl.n}{6}
\hdset{gcm.expl.wins}{0}
\hdset{gcm.gcmlogistic.best}{$1.4\times10^{-15}$}
\hdset{gcm.gcmlogistic.factor}{$2\times10^{11}$}
\hdset{gcm.gcmlogistic.hd}{$2.2\times10^{-4}$}
\hdset{gcm.gcmlogistic.lp.ratio}{1.00}
\hdset{gcm.gcmtent.best}{$2.4\times10^{-5}$}
\hdset{gcm.gcmtent.factor}{7}
\hdset{gcm.gcmtent.hd}{$1.6\times10^{-4}$}
\hdset{gcm.gcmtent.lp.ratio}{1.00}
\hdset{gcm.local.spread}{13}
\hdset{gcm.n}{12}
\hdset{gcm.randtent.best}{$6.3\times10^{-6}$}
\hdset{gcm.randtent.factor}{363}
\hdset{gcm.randtent.hd}{$2.3\times10^{-3}$}
\hdset{gcm.randtent.lp.ratio}{1.01}
\hdset{gcm.ratio.max}{$2\times10^{11}$}
\hdset{gcm.ratio.min}{6.4}
\hdset{gcm.wins}{0}
\hdset{l96x.n}{1}

\hdset{v40.c1a.n}{18}
\hdset{v40.c1a.ok}{18}
\hdset{v40.c1b.n}{18}
\hdset{v40.c1b.ok}{18}
\hdset{v40.c2.n}{0}
\hdset{v40.c2.ok}{0}
\hdset{v40.c3.n}{10}
\hdset{v40.c3.ok}{10}
\hdset{v40.c4.n}{9}
\hdset{v40.c4.ok}{9}
\hdset{v40.imp.list}{Lorenz-96, $x_1$, seed 30, 0.56 times the second rule's error}
\hdset{v40.imp.n}{1}
\hdset{v41.all}{yes}
\hdset{v41.c1a.n}{18}
\hdset{v41.c1a.ok}{18}
\hdset{v41.c1b.n}{18}
\hdset{v41.c1b.ok}{18}
\hdset{v41.c2.n}{3}
\hdset{v41.c2.ok}{3}
\hdset{v41.c3.n}{10}
\hdset{v41.c3.ok}{10}
\hdset{v41.c4.n}{9}
\hdset{v41.c4.ok}{9}
\hdset{v41.chua.50.exact}{11.17}
\hdset{v41.chua.50.kinksonly}{3.46}
\hdset{v41.chua.50.poly3}{0.54}
\hdset{v41.chua.50.poly3poracle}{11.23}
\hdset{v41.chua.50.ratio}{13.6}
\hdset{v41.chua.50.splat}{6.97}
\hdset{v41.chua.50.splatpkinks}{7.38}
\hdset{v41.chua.51.exact}{12.29}
\hdset{v41.chua.51.kinksonly}{4.01}
\hdset{v41.chua.51.poly3}{0.60}
\hdset{v41.chua.51.poly3poracle}{12.33}
\hdset{v41.chua.51.ratio}{14.4}
\hdset{v41.chua.51.splat}{7.85}
\hdset{v41.chua.51.splatpkinks}{8.64}
\hdset{v41.chua.52.exact}{12.32}
\hdset{v41.chua.52.kinksonly}{3.69}
\hdset{v41.chua.52.poly3}{0.61}
\hdset{v41.chua.52.poly3poracle}{12.39}
\hdset{v41.chua.52.ratio}{14.3}
\hdset{v41.chua.52.splat}{7.74}
\hdset{v41.chua.52.splatpkinks}{8.65}
\hdset{v41.chua.ex.max}{12.32}
\hdset{v41.chua.ex.min}{11.17}
\hdset{v41.chua.kinkerr}{0.003}
\hdset{v41.chua.ratio.max}{14.4}
\hdset{v41.chua.ratio.min}{13.6}
\hdset{v41.chua.v3.max}{0.61}
\hdset{v41.chua.v3.min}{0.54}
\hdset{v41.chua.v4.max}{8.65}
\hdset{v41.chua.v4.min}{7.38}
\hdset{v41.ctrl.shut}{10}
\hdset{v41.harm.lost}{kinked delay map, $D=5$, starting point 50; kinked delay map, $D=5$, starting point 51}
\hdset{v41.harm.lost.factor}{1.09--1.21}
\hdset{v41.harm.n}{9}
\hdset{v41.harm.wins}{7}
\hdset{v41.imp.list}{Lorenz-96, $x_1$, seed 50, 0.08 times the second rule's error; Lorenz-96, $x_1$, seed 51, 0.34 times the second rule's error; kinked delay map, $D=5$, starting point 50, 0.38 times the second rule's error}
\hdset{v41.imp.n}{3}
\hdset{v41.net.gcm_logistic.best}{$1.4\times10^{-15}$}
\hdset{v41.net.gcm_logistic.bestname}{polynomial (all)}
\hdset{v41.net.gcm_logistic.exact}{$1.4\times10^{-15}$}
\hdset{v41.net.gcm_logistic.v4}{$1.4\times10^{-15}$}
\hdset{v41.net.gcm_tent.best}{$2.6\times10^{-5}$}
\hdset{v41.net.gcm_tent.bestname}{ReLU network (all)}
\hdset{v41.net.gcm_tent.exact}{$5.7\times10^{-16}$}
\hdset{v41.net.gcm_tent.v4}{$9.6\times10^{-16}$}
\hdset{v41.net.n}{18}
\hdset{v41.net.near}{12}
\hdset{v41.net.rand_tent.best}{$1.0\times10^{-5}$}
\hdset{v41.net.rand_tent.bestname}{ReLU network (all)}
\hdset{v41.net.rand_tent.exact}{$4.3\times10^{-16}$}
\hdset{v41.net.rand_tent.v4}{$2.2\times10^{-15}$}
\hdset{v41.net.ratio.max}{$6\times10^{12}$}
\hdset{v41.net.ratio.med}{$2\times10^{11}$}
\hdset{v41.net.ratio.min}{$4\times10^{9}$}
\hdset{v41.net.worst.factor}{502}
\hdset{v4p.l96.n}{4}
\hdset{v4p.l96.same}{4}
\hdset{v4p.maps.better}{3}
\hdset{v4p.maps.better.list}{kinked delay map, $D=5$, starting point 2, 0.28 times the second rule's error; Lorenz-96, $x_1$, seed 2, 0.38 times the second rule's error; Lorenz-96, $x_1$, seed 1, 0.51 times the second rule's error}
\hdset{v4p.maps.n}{60}
\hdset{v4p.maps.same}{57}
\hdset{v4p.maps.worse}{0}
\hdset{v4p.net.all}{18}
\hdset{v4p.net.better}{18}
\hdset{v4p.net.n}{12}
\hdset{v4p.net.wins}{12}
\hdset{v4p.total}{82}

\hdset{roll.lozi20_ic50.exact.med}{702}
\hdset{roll.lozi20_ic50.exact.max}{769}
\hdset{roll.lozi20_ic50.lp_sel.med}{180}
\hdset{roll.lozi20_ic50.lp_sel.max}{536}
\hdset{roll.lozi20_ic50.smap_sel.med}{184}
\hdset{roll.lozi20_ic50.smap_sel.max}{436}
\hdset{roll.lozi20_ic50.lolimot_sel.med}{453}
\hdset{roll.lozi20_ic50.lolimot_sel.max}{673}
\hdset{roll.lozi20_ic50.lolimotq_sel.med}{426}
\hdset{roll.lozi20_ic50.lolimotq_sel.max}{550}
\hdset{roll.lozi20_ic50.v3.med}{699}
\hdset{roll.lozi20_ic50.v3.max}{775}
\hdset{roll.lozi20_ic50.longer}{200}
\hdset{roll.lozi20_ic50.n}{200}
\hdset{roll.henon20_ic50.exact.med}{504}
\hdset{roll.henon20_ic50.exact.max}{574}
\hdset{roll.henon20_ic50.lp_sel.med}{504}
\hdset{roll.henon20_ic50.lp_sel.max}{574}
\hdset{roll.henon20_ic50.smap_sel.med}{140}
\hdset{roll.henon20_ic50.smap_sel.max}{212}
\hdset{roll.henon20_ic50.lolimot_sel.med}{298}
\hdset{roll.henon20_ic50.lolimot_sel.max}{362}
\hdset{roll.henon20_ic50.lolimotq_sel.med}{498}
\hdset{roll.henon20_ic50.lolimotq_sel.max}{572}
\hdset{roll.henon20_ic50.v3.med}{504}
\hdset{roll.henon20_ic50.v3.max}{574}
\hdset{roll.henon20_ic50.longer}{18}
\hdset{roll.henon20_ic50.n}{200}
\hdset{roll.kinkd4_ic50.exact.med}{37}
\hdset{roll.kinkd4_ic50.exact.max}{45}
\hdset{roll.kinkd4_ic50.lp_sel.med}{5}
\hdset{roll.kinkd4_ic50.lp_sel.max}{25}
\hdset{roll.kinkd4_ic50.smap_sel.med}{5}
\hdset{roll.kinkd4_ic50.smap_sel.max}{17}
\hdset{roll.kinkd4_ic50.lolimot_sel.med}{5}
\hdset{roll.kinkd4_ic50.lolimot_sel.max}{18}
\hdset{roll.kinkd4_ic50.lolimotq_sel.med}{5}
\hdset{roll.kinkd4_ic50.lolimotq_sel.max}{22}
\hdset{roll.kinkd4_ic50.v3.med}{5}
\hdset{roll.kinkd4_ic50.v3.max}{21}
\hdset{roll.kinkd4_ic50.longer}{37}
\hdset{roll.kinkd4_ic50.n}{200}

\hdset{chuafig.err.poly3}{$2.2\times10^{-1}$}
\hdset{chuafig.err.splatpkinks}{$1.2\times10^{-6}$}

\hdset{cost.n.hd.exp}{0.82}
\hdset{cost.n.hd.1e3}{1.7}
\hdset{cost.n.hd.3e4}{17}
\hdset{cost.n.lp.1e3}{1.7}
\hdset{cost.n.lp.3e5}{7.2}
\hdset{cost.n.sm.1e3}{1.3}
\hdset{cost.n.sm.3e5}{22}
\hdset{cost.d.lozi.min}{9}
\hdset{cost.d.lozi.max}{10}
\hdset{cost.d.henon.min}{11}
\hdset{cost.d.henon.max}{20}
\hdset{cost.d.ratio}{1.0}
\hdset{cost.mg.min}{33}
\hdset{cost.mg.max}{135}
\hdset{cost.nn.min}{5.8}
\hdset{cost.nn.max}{9.6}
\hdset{cost.nn.n}{18}
\hdset{cost.d.lp.med}{2.9}
\hdset{cost.d.lp.max}{7}
\hdset{cost.d.sm.med}{1.3}
\hdset{cost.mem.splats.min}{2{,}244}
\hdset{cost.mem.splats.max}{4{,}682}
\hdset{cost.mem.fields}{12}
\hdset{cost.mem.dev}{23}
\hdset{cost.mem.min}{20{,}196}
\hdset{cost.mem.max}{79{,}594}
\hdset{cost.mem.ratio.min}{2}
\hdset{cost.mem.ratio.max}{8}
\hdset{cost.nn.params.min}{19{,}137}
\hdset{cost.nn.params.max}{223{,}745}

\hdset{abl.a1}{held}
\hdset{abl.a2}{held}
\hdset{abl.a3}{held}
\hdset{abl.units}{6}
\hdset{abl.sel.min}{682}
\hdset{abl.sel.max}{$1.7\times10^{14}$}
\hdset{abl.sel.henon.min}{$1.7\times10^{14}$}
\hdset{abl.sel.mg.min}{682}
\hdset{abl.sel.mg.max}{$1.1\times10^{4}$}
\hdset{abl.later.pct}{4}
\hdset{abl.same}{6}
\hdset{abl.henon.full}{$1.1$}
\hdset{abl.henon.end.max}{$6.1\times10^{-15}$}
\hdset{abl.mg.full}{$2.3\times10^{-9}$}
\hdset{abl.mg.end.min}{$2.0\times10^{-13}$}
\hdset{abl.mg.end.max}{$3.4\times10^{-12}$}
\hdset{abl.henon.win}{2--7}
\hdset{abl.mg.win}{16}
\hdset{abl.henon.lags}{18, 19}

\hdset{ft.chua}{$1.2\times10^{3}$}
\hdset{ft.shell}{$3.1\times10^{-8}$}
\hdset{ft.l96}{4}
\hdset{ft.l96.lo}{3}
\hdset{ft.l96.hi}{5}
\hdset{ft.l96.traj}{20}
\hdset{ft.fine}{16}

\hdset{prec.systems}{11}
\hdset{prec.steps}{2{,}000}
\hdset{prec.identical}{100}

\newcommand{\fitwidth}[1]{\adjustbox{max width=\linewidth}{#1}}
\DeclareMathOperator*{\median}{median}

\journal{Chaos, Solitons and Fractals}
\predisplaypenalty=0\makeatletter\g@addto@macro\normalsize{\setlength\abovedisplayskip{5pt plus 2pt minus 2pt}\setlength\belowdisplayskip{5pt plus 2pt minus 2pt}\setlength\abovedisplayshortskip{0pt plus 2pt}\setlength\belowdisplayshortskip{3pt plus 2pt minus 1pt}}\makeatother\makeatletter\renewcommand\section{\@startsection{section}{1}{\z@}{10\p@ \@plus 4\p@ \@minus 2\p@}{5\p@ \@plus 2\p@ \@minus 1\p@}{\normalsize\bfseries\boldmath}}\renewcommand\subsection{\@startsection{subsection}{2}{\z@}{7\p@ \@plus 3\p@ \@minus 2\p@}{2\p@ \@plus 2\p@ \@minus 1\p@}{\normalfont\normalsize\itshape}}\renewcommand\elsparagraph{\@startsection{paragraph}{4}{0\z@}{5\p@ \@plus 3\p@ \@minus 2\p@}{-6\p@}{\normalfont\itshape}}\makeatother\interfootnotelinepenalty=0\usepackage[font=footnotesize,labelfont=bf,skip=3pt]{caption}
\begin{document}

\begin{frontmatter}

\title{Chaos Gaussian splatting for forecasting high-dimensional chaotic maps}

\author[usp]{Daniel Ortiz Valete\corref{cor1}}
\ead{valeda02@usp.br}
\author[usp]{Gonzalo Travieso}
\ead{gonzalo@ifsc.usp.br}
\author[usp]{Odemir Martinez Bruno}
\ead{bruno@ifsc.usp.br}
\affiliation[usp]{organization={S\~{a}o Carlos Institute of Physics, University of S\~{a}o Paulo},
            addressline={Avenida Trabalhador S\~{a}o-carlense 400},
            city={S\~{a}o Carlos},
            postcode={13566-590},
            state={SP},
            country={Brazil}}

\begin{abstract}
Local forecasters of chaotic time series lose accuracy as the input dimension grows. Some high-dimensional maps
update each value from few inputs: a few delays, lattice neighbours, or one aggregate of all sites.
High-dimensional chaos Gaussian splatting (\hd{}) selects those inputs from the data and fits hinged Gaussian splat
fields on them; for lattices, globally coupled networks and flows it
fits additive, mean-field or projection components, and vector fields through their integrator. We show that near a
kink the mean squared error of a local polynomial falls only as $n^{-3/D}$ for a sampling density bounded there. \hd{} was developed in three stages,
each frozen before its test data were generated. On fresh units it was within 5\% of the best baseline on all
$\num{v2.units}$ units of generalised Lozi and H\'enon maps of dimension 5 to 200 and of the Mackey--Glass equation,
with errors at most $\num{v2.lozi.worst}$ on the Lozi maps (which hinged splats represent exactly); the most accurate method, or within 5\% of it, on all
$\num{v41.c1b.n}$ units of globally coupled networks; and on a chain of 16 coupled Chua circuits its vector field, with
kinks located from the data, stayed valid for $\num{v41.chua.v4.min}$--$\num{v41.chua.v4.max}$ Lyapunov times, against
$\num{v41.chua.v3.min}$--$\num{v41.chua.v3.max}$ for a cubic field and $\num{v41.chua.ex.min}$--$\num{v41.chua.ex.max}$
for the exact solver. A pre-registered ablation on two smooth maps attributed almost all the gain to delay selection. Selection missed weak delays on every kinked delay map with three to five active delays, and on a measured laser series a local polynomial was more accurate.
\end{abstract}


\end{frontmatter}
\hypersetup{pdfauthor={Daniel Ortiz Valete, Gonzalo Travieso, Odemir Martinez Bruno}}

\ifjournal\linenumbers\fi

\section{Introduction}\label{sec:intro}

\begin{figure*}[t]
\centering
\includegraphics[width=\textwidth]{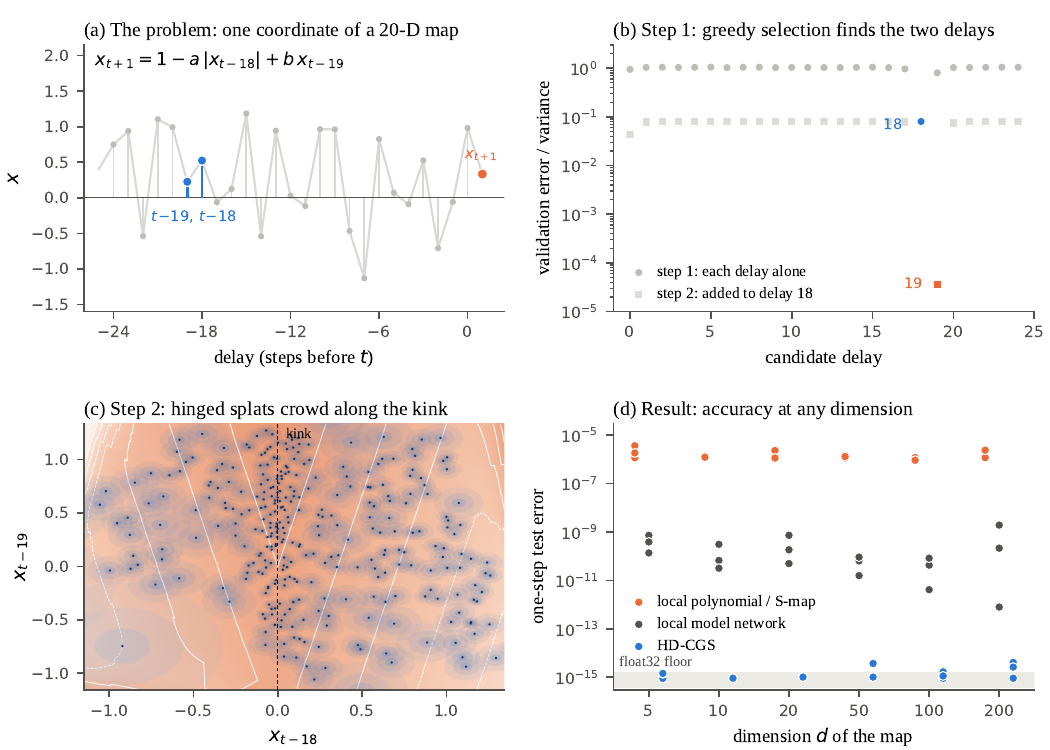}
\caption{\hd{} at a glance, on a 20-dimensional generalised Lozi map. (a)~The problem: one observed coordinate and a
window of its last 25 values, of which the map uses two (Eq.~\eqref{eq:sparse}). (b)~Step~1 of the rule: greedy
delay selection, the validation error of a local-linear fit for each candidate delay alone (circles) and added to the
first one chosen (squares). (c)~Step~2: a splat field of hinged local quadratics on the two selected delays (background:
the fitted map, white contours), splats drawn as alpha-composited discs; densification crowds them along the kink
$x_{t-18}=0$. (d)~The result: one-step test error of \hd{}, of the better of the two local model networks and of the
better of the local polynomial and the S-map, on the fresh initial conditions 20--22 of the generalised Lozi maps,
$d=5$ to $200$, $n=10^4$ (each point one run).}
\label{fig:overview}
\end{figure*}

\paragraph{The problem: effective dimension} In recursive forecasting, errors of the learned one-step map grow at
the rate of the largest Lyapunov exponent~\cite{ott2002chaos}, so the map must be learned far more precisely than one
step needs. Local methods~\cite{farmer1987predicting,casdagli1989nonlinear,sugihara1994nonlinear} fit it from each
query's nearest neighbours, whose radius shrinks only as $n^{-1/D}$ in the input dimension $D$~\cite{stone1982optimal}:
with a delay window as long as a high-dimensional system needs, no feasible amount of data makes the neighbourhoods
small. Chaos Gaussian splatting~\cite{valete2026chaossplat}, which we call \ld{} (low-dimensional CGS) to tell it from
the method of this paper, replaces the neighbourhoods by hinged Gaussian ``splats'' carrying local
quadratics, after 3D Gaussian splatting~\cite{kerbl20233d}, which TimeGS~\cite{wang2026forecasting} has applied to
time-series forecasting. On low-dimensional maps it reaches the float32 rounding floor; on the full window of a
20-dimensional Lozi map it fails, as does every local method we ran (one-step test MSE on a window of $L=25$ values,
$n=10^4$, series variance about $0.3$: local polynomial $\num{l.lozi.20.10000.lp}$, S-map
$\num{l.lozi.20.10000.smap}$, \ld{} $\num{l.lozi.20.10000.v1}$, validated global polynomial
$\num{l.lozi.20.10000.poly}$).

\paragraph{Few inputs} Several standard high-dimensional maps nevertheless update each value from few inputs.
Generalised H\'enon and Lozi maps of any dimension $d$~\cite{baier1990maximum}, read through one coordinate, use two of
the last $d$ values (Eq.~\eqref{eq:sparse}); a site of a coupled map lattice~\cite{kaneko1984period} or of a
chain of coupled standard maps~\cite{chirikov1979universal,kaneko1989diffusion} depends on its neighbours; a site of a
globally coupled network~\cite{kaneko1990clustering} on itself and one sum over all sites. The number of those inputs,
not $d$, sets the difficulty~\cite{stone1985additive,hastie1990generalized}.

\paragraph{Contributions} High-dimensional chaos Gaussian splatting (\hd{}, Fig.~\ref{fig:overview}) finds those
inputs from the data and fits \ld{}'s splats on them. We contribute (i)~a forecasting rule that selects the inputs,
fits hinged splat fields that can represent piecewise-affine maps exactly, and combines them by a filtered median that
is exact wherever most fits are (\S\ref{sec:method}); (ii)~for the families whose update is a sum or an aggregate, the
component that matches its structure, and for flows a vector field fitted through its integrator
(\S\ref{sec:families}); (iii)~the error rate of a local polynomial at a kink, $n^{-3/D}$, which explains why local
methods stall on kinked maps (\S\ref{sec:theory}); and (iv)~a test on fresh data of a rule frozen in three stages,
reporting every unit, losses included (\S\S\ref{sec:protocol}--\ref{sec:extensions}). Section~\ref{sec:cost} gives the
cost, \S\ref{sec:discussion} what the components contribute, and \S\ref{sec:limits} where \hd{} does not help.

\section{Model and method}\label{sec:method}\label{sec:background}

\subsection{Hinged splat fields}\label{sec:splats}
We use the notation of \ld{}~\cite{valete2026chaossplat}: delay windows
$x_t=(s_t,\dots,s_{t-L+1})^\top$, targets $y_t=s_{t+1}$, a model $\hat F$ of $F(x_t)=y_t$ fitted on training pairs,
every choice made on a later validation segment. A \emph{splat field} on inputs $z\in\mathbb{R}^D$ is
\begin{equation}
  \begin{aligned}
  \hat F(z)&=\sum_{k\in\mathcal N(z)} a_k(z)\,\tilde P_k\!\big((z-\mu_k)/\sigma_k\big),\\
  a_k(z)&\propto \exp\!\big(-\tfrac12\|z-\mu_k\|^2/\sigma_k^2\big),
  \end{aligned}
  \label{eq:field}
\end{equation}
a partition of unity over the four nearest splats, each with a local quadratic $P_k$ and up to two hinges,
\begin{equation}
  \begin{aligned}
  \tilde P_k(u)&=P_k(u)+\sum_{j\le H_k}\kappa_{kj}\,\psi_{kj}\big(n_{kj}^\top u-c_{kj}\big),\\
  \psi_{kj}(s)&\in\{|s|,\pm s\},
  \end{aligned}
  \label{eq:hinge}
\end{equation}
whose \emph{crease} is $n_{kj}^\top u=c_{kj}$; $\psi_{kj}=|\cdot|$ only where the splat's training points lie on both
sides. For fixed centres, widths and hinges, $\hat F$ is linear in its coefficients (sparse least squares); centres
are added and removed by error-driven densification as in Gaussian splatting, and a hinge is kept only if it lowers
the validation error. Other settings are \ld{}'s~\cite{valete2026chaossplat}. Without hinges, Eq.~\eqref{eq:field} is a
local model network~\cite{nelles1996basis}; splat regression~\cite{daniels2026splat} fits splats by a gradient flow;
the hinges are hinging hyperplanes~\cite{breiman1993hinging,friedman1991multivariate}.

\subsection{The rule}\label{sec:core}
On a scalar series \hd{} has three steps, after an optional state cleaning, kept only if it lowers the validation
error: each point (next value and selected delays) is projected onto its neighbours' local tangent
plane~\cite{grassberger1993noise,kantz2004nonlinear} (three passes, 30 neighbours), and forecast inputs are cleaned
causally, so a forecast never uses the observation it predicts.

\paragraph{1.\ Delay selection} Greedily, from the last $L$ values ($L=25$, or $d+5$ if larger), the delay that most lowers a local-linear
fit's validation error ($k=20$), while it falls by 10\%, up to six.

\paragraph{2.\ Pool, crease occlusion, filtered median} Twelve hinged splat fields on the selected delays
($P\in\{20,30,40\}$ points per splat, four seeds). A splat is left out of the blend where a neighbour's crease
separates it from the query: splats stop at the creases they find.\footnote{Unless it models that crease itself with a
two-sided hinge. Without occlusion, points just across a crease are blended from splats fitted to the other side, a
failure validation cannot see (\ref{sec:v2ablation}).} The forecast is the pointwise median of the fits within ten
times the best validation error (\S\ref{sec:median}).

\paragraph{3.\ Noise gate} Above 1000 rounding floors of validation error, wider splat pools, the local polynomial
and the S-map are tried, each kept only if it validates better. The rounding floor is the mean of
$\mathrm{spacing}(y)^2/12$; the noise-free series here stay far below 1000 floors, the noisy ones exceed it by orders
of magnitude. The second pool has $K_0\in\{16,32\}$ initial splats on $\min(128,K_0)$ cells, four seeds, and the same
hinges, occlusion, filter and median (\ld{}'s 128 initial splats each fit their share of the noise); it replaces
step~2's median if its validation error is lower. The local polynomial and the S-map use the baselines' validated
grids, on the selected delays and on the full window (a fixed subsample of 2000 training rows), and replace the
forecast if their validation error is at least 5\% lower. At the floor, where validation cannot tell candidates apart,
the gate stays shut.

\subsection{Components by family}\label{sec:families}
Other families need a component that matches how their update is built (Table~\ref{tab:families}); every component is
\ld{}'s splat field, a hinge or a fit through an integrator, and the network components and located kinks sit behind
the noise gate of step~3. On a \emph{lattice} the update of a site is a sum of functions of single neighbours
(\S\ref{sec:additive-theory}; of pairs on coupled standard maps), so \hd{} fits a one-dimensional splat field per
stencil input, backfitted and then solved jointly, and adds up to six two-dimensional components greedily (a
second-order ANOVA). An \emph{angle observable} is a smooth map composed with a wrap: the targets are lifted along a
minimum spanning tree of the training inputs and the forecasts wrapped back (Proposition~\ref{prop:mst}). In a
\emph{globally coupled network} a site depends on itself and one sum over all sites: \hd{} fits a mean field
$y_i=h(x_i)+\frac1N\sum_j g(x_j)$, or a projection $y_i=H(a_i^\top x)$ along one direction of the
state~\cite{li1992principal}, with $h$, $g$, $H$ splat fields. A \emph{flow} is sampled, and a one-step stencil map of a
stiff flow must learn how strongly the finest scales are damped, which the data cannot teach (on
Kuramoto--Sivashinsky every one-step stencil model diverged within two steps); \hd{} instead fits the vector field,
linear in its coefficients, so that its RK4 step reproduces the next sample, each iteration a linear least-squares
problem with the stage states held fixed (\ref{app:protocol}). The field is a stencil polynomial, or a local linear
operator plus a local quadratic; with kinks, a splat field of the site's value with hinges $|x_i-k|$ at kinks located
from the data.

\begin{table*}[t]
\centering
\caption{The structure each family's update has and the component \hd{} fits to it.}
\label{tab:families}
\small\setlength{\tabcolsep}{3pt}
\begin{tabular}{>{\raggedright\arraybackslash}p{0.24\columnwidth}>{\raggedright\arraybackslash}p{0.33\columnwidth}>{\raggedright\arraybackslash}p{0.37\columnwidth}}
\hline
Family & Update uses & Component \\
\hline
Generalised maps & a few delays & hinged splat field on the selected delays \\
Lattices & a sum over single neighbours & additive splat fields, backfitted \\
Angle observables & a smooth map, wrapped & splat field on lifted targets \\
Globally coupled networks & the site and one global sum & mean field or projection \\
Flows & the vector field & field fitted through the integrator \\
\hline
\end{tabular}
\end{table*}

\section{Theory}\label{sec:theory}

\subsection{Sparse delay structure}\label{sec:sparse}
The generalised H\'enon maps~\cite{baier1990maximum} and their piecewise-affine analogues, generalised Lozi maps (cf.\
the higher-dimensional Lozi maps of~\cite{bilal2022higher}), of dimension $d\ge2$ are
\begin{equation}
  \begin{aligned}
  &x_1'=G(x_{d-1},x_d),\qquad x_i'=x_{i-1}\ (2\le i\le d),\\
  &G(u,w)=\begin{cases}a-u^2-bw & \text{(H\'enon)},\\ 1-a|u|+bw & \text{(Lozi)},\end{cases}
  \end{aligned}
  \label{eq:genmaps}
\end{equation}
($d=2$: H\'enon~\cite{henon1976two} and Lozi~\cite{lozi1978attracteur}).

Observed through $s_t=x_1(t)$, the shift gives $x_i(t)=s_{t-i+1}$, so the maps~\eqref{eq:genmaps} satisfy exactly
\begin{equation}
  s_{t+1}=G(s_{t-d+2},s_{t-d+1}).
  \label{eq:sparse}
\end{equation}
So $D=2$ of $L$ inputs matter: the delay window is an exact, sparse representation, not only a Takens
embedding~\cite{takens1981detecting}.

\subsection{Rates: smooth maps and the kink band}\label{sec:rates}
On noise-free data a local quadratic reproduces a quadratic map (H\'enon) to the rounding floor at every
$n$;\footnote{For $\beta$ bounded derivatives and noisy samples the best rate is
$n^{-2\beta/(2\beta+D)}$~\cite{stone1982optimal}; a polynomial of degree $q$ is reproduced exactly from any
$\binom{D+q}{q}$ points in general position.} a piecewise-affine map is fitted exactly except within one neighbourhood radius of
the kink, the \emph{kink band}.

\begin{proposition}[kink-band rate]\label{prop:kink}
Let $F$ be affine on either side of a hyperplane $\Pi$ in $\mathbb{R}^D$, with gradient jump $\Delta$ across $\Pi$.
Assume that near $\Pi$ the invariant measure has a density bounded above and below, with mass $\varrho\,\mathrm{d}r$
in a slab of width $\mathrm{d}r$ parallel to $\Pi$, and that the empirical distribution of the $n$ noise-free samples
converges to it (as for an ergodic orbit), so that a local polynomial fitted to the $k$ nearest samples ($k$ fixed) has
neighbourhood radius $h\asymp(k/n)^{1/D}$. Then its mean squared error over the invariant measure, as $n\to\infty$, is
\begin{equation}
  \mathrm{MSE}=C\,\Delta^2\varrho\,h^3\,(1+o(1))\ \asymp\ \Delta^2\varrho\,(k/n)^{3/D},
  \label{eq:kinkrate}
\end{equation}
with $C$ a constant that depends on the fit's degree and kernel only.
\end{proposition}

For $D=2$ that is a factor of $31.6$ per decade of data; on a 20-dimensional window, $n^{-3/20}$, almost none. On a
singular invariant measure, with local dimension $d$ near $\Pi$ and dimension $\alpha$ across it ($d=D$, $\alpha=1$ for a
density), the same scaling argument gives $(k/n)^{(2+\alpha)/d}$.
Hinged splats can avoid it:

\begin{proposition}[exact representation by hinged splats]\label{prop:exact}
If $F$ is affine on either side of a hyperplane $\Pi$ on the inputs where it is evaluated, a splat field~\eqref{eq:field}
whose splats each carry the hinge $\Pi$ (expressed in their local coordinates) and whose design matrix has full
column rank on the training data represents $F$ exactly, and least squares on noise-free data returns it.
\end{proposition}

On the Lozi map's two delays $\Pi=\{u=0\}$, so with correctly located hinges only rounding error remains. The
proposition concerns representation, not recovery: whether the hinge search finds $\Pi$ is shown by the results
(\S\ref{sec:maps}; Table~\ref{tab:v4chua}).\footnote{The difficulty is statistical: each splat
locates its hinge from its own points, and a splat with few points straddling the kink can misorient or miss it;
densification, which multiplies splats at the kink, makes exactly such splats, so \hd{} keeps about $P$ points per
splat.}

\subsection{When the median of fits is exact}\label{sec:median}
\begin{figure}[t]
\centering
\includegraphics[width=\linewidth]{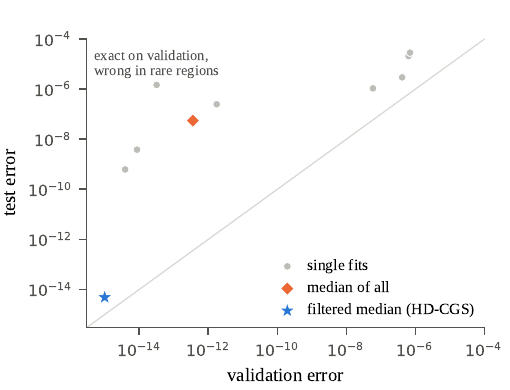}
\caption{Why a filtered median, on the 20-dimensional generalised Lozi map (development data): validation against
test error of single fits of the pool, of the median of all fits, and of the median of the fits within ten times the
best validation error (\hd{}). Some fits are exact on validation and fail in regions validation never visits; the
median of all fits misses, the filtered median does not (\S\ref{sec:median}).}
\label{fig:median}
\end{figure}

Fits differing only in seed or cap fail in different regions (Fig.~\ref{fig:median}). Let
$A_j=\{z:|\hat F_j(z)-F(z)|>\varepsilon\}$ be the \emph{failure set} of fit $j$ of $M$.

If fewer than $M/2$ of the sets $A_j$ contain $z$, then $|\median_j\hat F_j(z)-F(z)|\le\varepsilon$, since the median
of $M$ numbers lies in any interval that holds more than half of them. The median is therefore exact wherever the
fits' failure sets overlap in fewer than half of the fits.
Validation catches large failure sets (the filter); the median outvotes small ones it cannot see.

\section{Experimental protocol}\label{sec:protocol}

\paragraph{Stages and claims} \hd{} was developed in three stages, each frozen before its confirmation data existed
(Table~\ref{tab:stages}); a method wins a unit when its score is within 5\% of the best. The \emph{floor} is the exact
map's error on the same float32 inputs: a model at the floor has learned the map to the data's precision.

\paragraph{Systems} Generalised H\'enon and Lozi maps~\eqref{eq:genmaps}, $d=5$ to 200, and the Mackey--Glass
equation~\cite{mackey1977oscillation} ($\tau=30$, 100), observed through one coordinate in float32, with $n=10^4$
training and 2500 validation values; three globally coupled networks of 16 logistic or tent
maps~\cite{kaneko1990clustering}, every site observed; a ring of 16 coupled Chua circuits~\cite{chua1986double}
(48 variables, kinks at $x_i=\pm1$); and the further families of Table~\ref{tab:further}: coupled map
lattices~\cite{kaneko1984period}, standard maps~\cite{kaneko1989diffusion}, noisy maps and three smooth flows. The
settings of every system are in \ref{app:protocol}.

\paragraph{Baselines} The Farmer--Sidorowich local polynomial~\cite{farmer1987predicting} (LP) and the
S-map~\cite{sugihara1994nonlinear}, both on \hd{}'s selected delays (LP$_\mathrm{sel}$, S-map$_\mathrm{sel}$), so that
the comparison isolates the model from the selection, and on the full window; \ld{}'s compact mode; a validated global
polynomial; the local model trees LOLIMOT and LOLIMOT-Q~\cite{nelles1996basis}, the closest relatives of a splat field;
local NG-RC~\cite{gauthier2021next}; and a neural network. Networks add a ReLU network and the global polynomial on all
inputs; flows add SINDy~\cite{brunton2016discovering} and parallel reservoir computers~\cite{pathak2018model}. Every
method is tuned on the same validation data: the local methods over \ld{}'s grids, extended wherever the validated
neighbour count lies at an edge; the neural network over eight architectures (depth 3 or 4, width 64 or 256, tanh or
ReLU) and two further seeds of the best; the reservoirs over spectral radius, input scale, leak and ridge (details in
\ref{app:protocol}).

\paragraph{Scores} Maps: the one-step test MSE on the stored series (from the 40th test value) and the unexplained
variance $1-R^2$ after five closed-loop steps. Lattices and flows: the one-step MSE over all sites of the 40 test
trajectories and the valid prediction time (VPT)~\cite{pathak2018model}, the time in Lyapunov times until the
normalised closed-loop error $\|\hat x(t)-x(t)\|/\sigma$ first exceeds $0.5$ (mean $\pm$ standard error); the exact
map's VPT, limited by float32 rounding, is the ceiling.

\begin{table}[tbp]
\centering
\caption{The three stages of \hd{}. Lattices and the standard maps were confirmed with their own rules. The
final confirmation's first attempt crashed on the Chua chain (a function removed before the freeze); the rule was frozen
again unchanged and confirmed in full on new reserved units, with the first attempt reported beside it. Run post hoc on
the $\num{v4p.total}$ earlier confirmation units, R3 gave the earlier forecast on every Lozi, H\'enon and
Mackey--Glass unit, so those results are R3's; the noisy maps, Kuramoto--Sivashinsky and the shell model rest on R2's
confirmation.}
\label{tab:stages}
\small\setlength{\tabcolsep}{3pt}
\begin{tabular}{>{\raggedright\arraybackslash}p{0.10\columnwidth}>{\raggedright\arraybackslash}p{0.13\columnwidth}>{\raggedright\arraybackslash}p{0.34\columnwidth}>{\raggedright\arraybackslash}p{0.32\columnwidth}}
\hline
Stage & Frozen & Adds & Confirmed on \\
\hline
R1 & 7 Nov & steps 1--2, state cleaning; flow fields fitted through the integrator on Kuramoto--Sivashinsky, to time
differences elsewhere & generalised maps and Mackey--Glass (ICs 20--22), noisy maps, three flows \\
R2 & 12 Nov & the wide pool behind the noise gate; every flow field fitted through the integrator & new noise-free and
noisy maps, flows, measured data; declared extensions (networks, reservoirs, kinked delay maps) \\
R3 (final) & 16 Nov & the gate's further candidates: local methods, mean field and projection, located kinks & 40
fresh units: networks, the Chua chain, 10 controls, 9 further units \\
\hline
\end{tabular}
\end{table}

\section{Maps and a flow with kinks}\label{sec:results}

\subsection{Generalised H\'enon, Lozi and Mackey--Glass maps}\label{sec:maps}
Selection found the two true delays in all $\num{v2.lags.ok}$ of $\num{v2.lags.n}$ runs, among up to 205
candidates. The piecewise-affine Lozi maps favour \hd{} by construction (\S\ref{sec:rates}), as the quadratic H\'enon
maps favour every local quadratic method; Mackey--Glass is smooth and has no sparse delay representation.

\begin{figure*}[t]
\centering
\includegraphics[width=\textwidth]{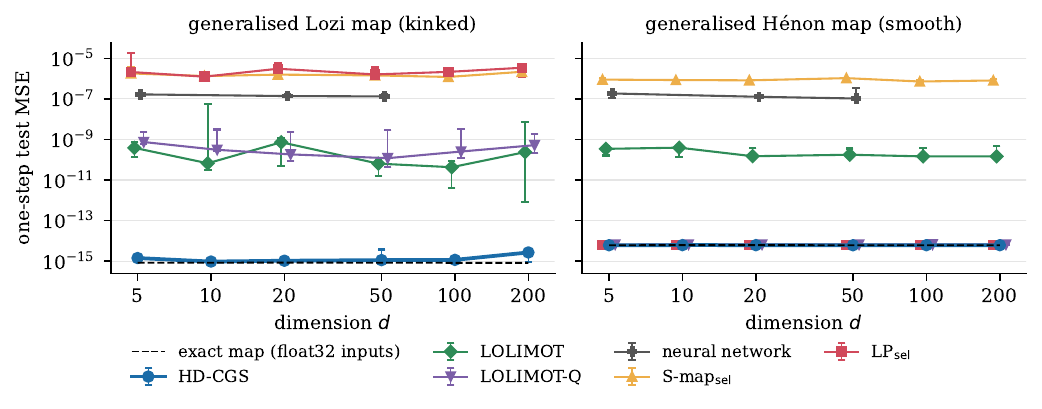}
\caption{One-step test MSE against the dimension $d$ on fresh initial conditions
(R1's confirmation, ICs 20--22, $n=10^4$; medians, with bars over the three ICs; tied methods shifted
slightly sideways). Every baseline uses \hd{}'s selected delays. Dashed: the exact map on the same float32 inputs. Every unit: Table~\ref{tab:v2units}. In closed loop
(Fig.~\ref{fig:rollouts}) \hd{} on the 20-dimensional H\'enon map stayed valid for a median of
$\num{roll.henon20_ic50.v3.med}$ steps, tied with the exact map ($\num{roll.henon20_ic50.exact.med}$), the local
polynomial and LOLIMOT-Q; on the kinked delay map with $D=4$, where delay selection misses a true delay, every model
failed within a median of $\num{roll.kinkd4_ic50.v3.med}$ steps ($\num{roll.kinkd4_ic50.exact.med}$ for the exact map).
Lozi: \hd{}'s error was never above $\num{v2.lozi.worst}$; the better local model network, the most accurate baseline here,
stopped at $8\times10^{-13}$--$2\times10^{-9}$, and a neural network on the same delays at $1$--$2\times10^{-7}$ (less accurate than \hd{} on all
$\num{v2.nn.units}$ units it was run on); over five closed-loop steps \hd{}'s unexplained variance stayed below $10^{-14}$
at every dimension, against $10^{-10}$--$10^{-9}$ for the local model networks and $10^{-7}$--$10^{-5}$ for the other
baselines. H\'enon: \hd{} and LP$_\mathrm{sel}$ sat at the floor and LOLIMOT-Q within 10\% of it, as expected of a quadratic map and local
quadratic models (\S\ref{sec:rates}); the locally linear S-map and LOLIMOT did not, and crease occlusion, with no crease
to act on, changed no unit. Mackey--Glass: \hd{} was best or within 5\% of the best baseline on all six units (1.4 to 800 times below the local
polynomial); on two units at $\tau=100$ the rule without occlusion was lower still (by 14\% and a factor of two):
occlusion assumes creases, and on a smooth map it sometimes cuts splats that should blend. On the Lozi maps crease occlusion
made the difference: without it the rule stopped between $2\times10^{-14}$ and $5\times10^{-8}$ on 9 of the 18 units, at
every dimension from 10 to 200; with it, on none.}
\label{fig:dimension}
\end{figure*}

\hd{} was best or within 5\% on $\num{v2.wins}$ of $\num{v2.units}$ units, and on all $\num{v2.wins.base}$ against
baselines alone (Fig.~\ref{fig:dimension}, Table~\ref{tab:v2units}). On the Lozi maps, $d=5$ to 200, its error was
$\num{v2.lozi.ratio.min}$--$\num{v2.lozi.ratio.max}$ times below the best local method, under $2\times10^{-15}$ in
$\num{v2.lozi.floor}$ of $\num{v2.lozi.n}$ runs; in closed loop ($d=20$) it stayed valid a median
$\num{roll.lozi20_ic50.v3.med}$ steps, as long as the exact map ($\num{roll.lozi20_ic50.exact.med}$; best baseline
$\num{roll.lozi20_ic50.lolimot_sel.med}$), outlasting every baseline on $\num{roll.lozi20_ic50.longer}$ of
$\num{roll.lozi20_ic50.n}$ windows (Fig.~\ref{fig:rollouts}).

\subsection{A flow with kinks: a chain of coupled Chua circuits}\label{sec:chua}
\begin{figure*}[t]
\centering
\includegraphics[width=\textwidth,trim=0 155.5bp 0 0,clip]{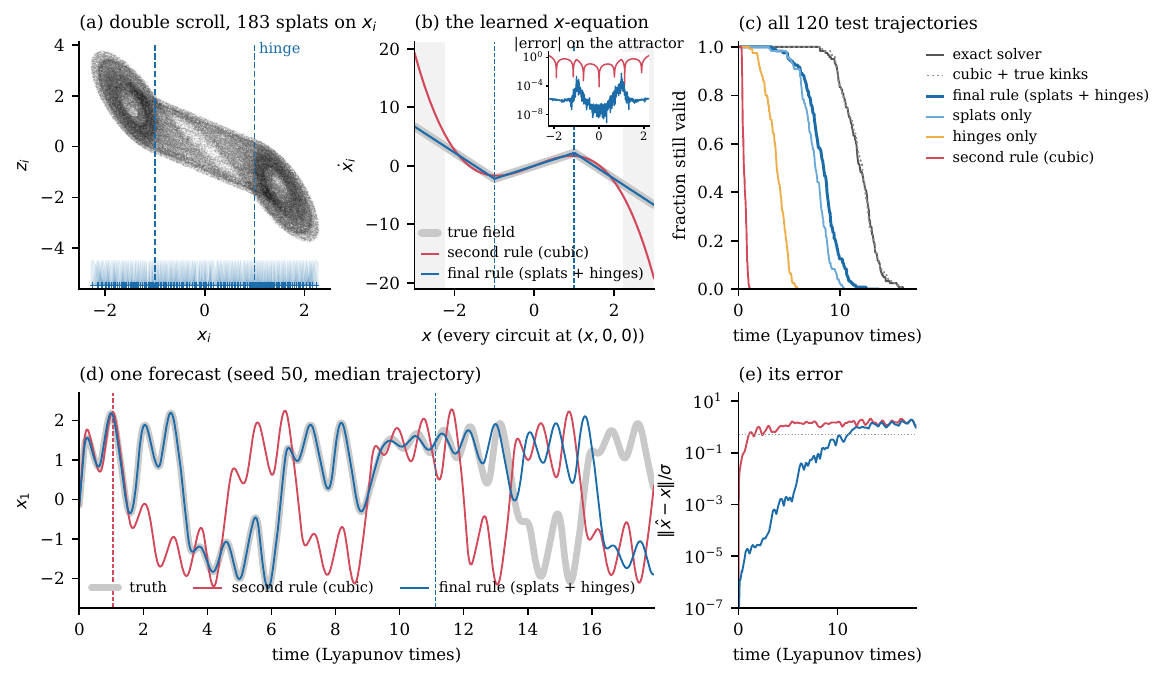}
\caption{\hd{} on the coupled Chua chain (48 variables, fresh seeds). (a)~The double scroll in $(x_i,z_i)$ for all
16 circuits' training states, the kinks \hd{} located (dashed) and its one-dimensional splats along $x_i$ (each drawn as
its Gaussian). (b)~The $x$-equation along the synchronised line, every circuit at $(x,0,0)$: the true field (grey), the cubic field (R2) and \hd{}'s field; inset: their errors on the attractor's range. (c)~The fraction of the 120 test trajectories
(three seeds) still valid at each time, until every model has lost all of them. A cubic cannot follow the field's
corners: along the synchronised line, the median error of the fitted $x$-equation is \num{chuafig.err.poly3} for the
cubic field (R2) and \num{chuafig.err.splatpkinks} for \hd{}.}
\label{fig:chua}
\end{figure*}

With hinges located from the data, \hd{} reached about two thirds of the exact solver's valid time, where R2's cubic
field stayed valid for under one Lyapunov time on average (Table~\ref{tab:v4chua}, Fig.~\ref{fig:chua}).

\begin{table*}[t]
\centering
\caption{The coupled Chua chain (the rerun, fresh seeds): valid prediction time in Lyapunov times (mean $\pm$ standard
error over 40 test trajectories) of each vector field fitted through the integrator, and the kinks \hd{} located.
Bold: \hd{}'s choice on validation. The hinge
search placed both kinks within $\num{v41.chua.kinkerr}$ of
$\pm1$ on every seed; the cubic given the true breakpoints, a reference rather than a method, matches the exact solver.}
\label{tab:v4chua}
\fitwidth{
\begin{tabular}{lccc}
\toprule
Vector field & seed 50 & seed 51 & seed 52\\
\midrule
exact solver (ceiling) & $11.17\pm0.27$ & $12.29\pm0.18$ & $12.32\pm0.28$\\
second rule: polynomial of degree 3 & $0.54\pm0.03$ & $0.60\pm0.03$ & $0.61\pm0.03$\\
linear + located hinges & $3.46\pm0.15$ & $4.01\pm0.15$ & $3.69\pm0.17$\\
linear + splat field & $6.97\pm0.19$ & $7.85\pm0.21$ & $7.74\pm0.23$\\
final rule: linear + splat field + hinges & \best{$7.38\pm0.24$} & \best{$8.64\pm0.24$} & \best{$8.65\pm0.26$}\\
polynomial + true breakpoints (reference) & $11.23\pm0.27$ & $12.33\pm0.20$ & $12.39\pm0.26$\\
\midrule
kinks located (true $\pm1$) & $-0.999, +0.998$ & $-0.999, +0.997$ & $-0.998, +0.999$\\
final rule's one-step test MSE & $2.6\times10^{-12}$ & $2.3\times10^{-12}$ & $3.9\times10^{-12}$\\
\bottomrule
\end{tabular}
}
\end{table*}

\section{Extensions: networks and further families}\label{sec:extensions}

\subsection{Dense coupling: globally coupled networks}\label{sec:gcm}
With the aggregate components \hd{} came within twice the exact map's error on $\num{v41.net.near}$ of
$\num{v41.net.n}$ fresh units, where R2 on selected inputs stayed above $10^{-4}$ (Table~\ref{tab:v4gcm}).

\begin{table*}[t]
\centering
\caption{Globally coupled networks~\cite{kaneko1990clustering} ($N=16$ logistic or tent maps and a random dense tent
network, every site observed). One-step test MSE, median over the units of each
network and set (two sites per seed), of R2 (map rule on the selected inputs), \hd{} and the best of the
baselines (the local methods and local model networks on the selected inputs, and LOLIMOT, a validated global
polynomial and a ReLU network on all 16 inputs), with the exact map on the float32 inputs as the floor. Bold: within
5\% of the best. The rerun is the confirmation; the first attempt and R2's extension (post hoc for \hd{}) are reported
beside it. \hd{} was at most $\num{v41.net.worst.factor}$ times above the exact map, where a few test points next
to a kink carry most of the error.}
\label{tab:v4gcm}
{\setlength{\tabcolsep}{4pt}\fitwidth{
\begin{tabular}{ll c lll ll l}
\toprule
Network & units & seeds & second rule & final rule & component & best baseline & & exact map\\
\midrule
globally coupled logistic & rerun & 50,51,52 & $2.1\times10^{-4}$ & \best{$1.4\times10^{-15}$} & mean field & \best{$1.4\times10^{-15}$} & polynomial (all) & $1.4\times10^{-15}$\\
globally coupled tent & rerun & 50,51,52 & $1.7\times10^{-4}$ & \best{$9.6\times10^{-16}$} & mean field & $2.6\times10^{-5}$ & ReLU network (all) & $5.7\times10^{-16}$\\
random tent network & rerun & 50,51,52 & $2.7\times10^{-3}$ & \best{$2.2\times10^{-15}$} & projection & $1.0\times10^{-5}$ & ReLU network (all) & $4.3\times10^{-16}$\\
\addlinespace
globally coupled logistic & first attempt & 30,31,32 & $2.1\times10^{-4}$ & \best{$1.4\times10^{-15}$} & mean field & \best{$1.4\times10^{-15}$} & polynomial (all) & $1.4\times10^{-15}$\\
globally coupled tent & first attempt & 30,31,32 & $1.6\times10^{-4}$ & \best{$6.4\times10^{-15}$} & mean field & $2.8\times10^{-5}$ & ReLU network (all) & $5.6\times10^{-16}$\\
random tent network & first attempt & 30,31,32 & $2.2\times10^{-3}$ & \best{$1.6\times10^{-15}$} & projection & $9.0\times10^{-6}$ & ReLU network (all) & $4.3\times10^{-16}$\\
\addlinespace
globally coupled logistic & second rule's extension & 1,2 & $2.2\times10^{-4}$ & \best{$1.4\times10^{-15}$} & mean field & \best{$1.4\times10^{-15}$} & polynomial (all) & $1.4\times10^{-15}$\\
globally coupled tent & second rule's extension & 1,2 & $1.6\times10^{-4}$ & \best{$4.1\times10^{-14}$} & mean field & $2.4\times10^{-5}$ & ReLU network (all) & $5.6\times10^{-16}$\\
random tent network & second rule's extension & 1,2 & $2.3\times10^{-3}$ & \best{$9.1\times10^{-15}$} & projection & $6.3\times10^{-6}$ & ReLU network (all) & $4.3\times10^{-16}$\\
\bottomrule
\end{tabular}
}}
\end{table*}

\begin{table*}[t]
\centering
\caption{The claims of \hd{}'s confirmation, decided before its data existed, on the fresh
units of the rerun and on the first attempt, whose Chua jobs crashed (\S\ref{sec:protocol}). On the ten controls the gate
stayed shut on $\num{v41.ctrl.shut}$ (maps at the rounding floor, Lorenz-96 at the exact solver), so the final rule gave
the second rule's forecast; on the nine further units it was never worse than the second rule and improved
$\num{v41.imp.n}$ (\num{v41.imp.list}): on a Lorenz-96 coordinate, which has no sparse delay representation, its
full-window candidates beat every baseline. Against the baselines it was best or within 5\% on $\num{v41.harm.wins}$ of
the nine; LOLIMOT led on the \num{v41.harm.lost}, by \num{v41.harm.lost.factor} (every unit in Table~\ref{tab:v4ctrl}).
The first attempt met the same claims on every unit it finished.}
\label{tab:v4claims}
\fitwidth{
\begin{tabular}{lll}
\toprule
Claim (decided before the data) & rerun (fresh units) & first attempt\\
\midrule
networks: final rule at least $100\times$ below the second (on $\ge15$ of 18) & 18/18, passed & 18/18, passed\\
networks: final rule best or within 5\% of the best (on $\ge15$ of 18) & 18/18, passed & 18/18, passed\\
Chua chain: final rule's VPT at least $5\times$ the second rule's (all 3) & 3/3, passed & crashed\\
controls: final rule within 5\% of the second (all 10) & 10/10, passed & 10/10, passed\\
no harm: final rule at most $1.05\times$ the second (all 9) & 9/9, passed & 9/9, passed\\
\bottomrule
\end{tabular}
}
\end{table*}

\begin{table*}[t]
\centering
\caption{Further families, on fresh units (details in \ref{app:further}): one-step test MSE (noisy maps: ratio to the
best baseline's) or valid prediction time (VPT) in Lyapunov times, for \hd{}, the best baseline and the exact map or
solver on the same float32 data. R2: the second rule's confirmation; lattices and standard maps: their own rules.
\hd{} was within 5\% of the best model on every noisy map; on the noisy H\'enon maps state cleaning put \hd{} $\num{v3.noise.henon.gain.min}$ to $\num{v3.noise.henon.gain.max}$\% below the best baseline and below the exact map
applied to the noisy inputs.}
\label{tab:further}
\small
\fitwidth{\begin{tabular}{llccc}
\toprule
Family (units) & Measure & \hd{} & Best baseline & Exact \\
\midrule
Noisy Lozi and H\'enon maps, R2 ($\num{v3.noise.n}$) & MSE / best baseline's & $\num{v3.noise.ratio.min}$--$\num{v3.noise.ratio.max}$ & 1 & -- \\
Coupled map lattice, $d=32$ / $64$ & one-step MSE & $\num{lat.32.1.hd}$ / $\num{lat.64.1.hd}$ & $\num{lat.32.1.local}$ / $\num{lat.64.1.local}$ & -- \\
 & VPT & $\num{lat.32.1.vpt.hd}$ / $\num{lat.64.1.vpt.hd}$ & $\num{lat.32.1.vpt.local}$ / $\num{lat.64.1.vpt.local}$ & $\num{lat.32.1.vpt.exact}$ / $\num{lat.64.1.vpt.exact}$ \\
Standard map ($\num{pconf.n}$ runs) & MSE, times below best & $\num{pconf.ratio.min}$--$\num{pconf.ratio.max}$ & 1 & -- \\
Coupled standard maps, $d=32$ & one-step MSE & $\num{csm.1.hd}$ & $\num{csm.1.lp}$ & -- \\
 & VPT & $\num{csm.1.vpt.hd}$ & $\num{csm.1.vpt.lp}$ & $\num{csm.1.vpt.exact}$ \\
Kuramoto--Sivashinsky, R2 (2 seeds) & VPT & $\num{v3f.ks.5.v3}$, $\num{v3f.ks.6.v3}$ & $\num{v3f.ks.5.sindy}$, $\num{v3f.ks.6.sindy}$ & $\num{v3f.ks.5.exact}$, $\num{v3f.ks.6.exact}$ \\
Lorenz-96, $d=40$ (2 seeds) & VPT & $\num{v3f.l96.5.v3}$, $\num{v3f.l96.6.v3}$ & $\num{v3f.l96.5.sindy}$, $\num{v3f.l96.6.sindy}$ & $\num{v3f.l96.5.exact}$, $\num{v3f.l96.6.exact}$ \\
Sabra shell model, R2 (2 seeds) & VPT & $\num{v3f.sabra.5.v3}$, $\num{v3f.sabra.6.v3}$ & $\num{v3f.sabra.5.sindy}$, $\num{v3f.sabra.6.sindy}$ & $\num{v3f.sabra.5.exact}$, $\num{v3f.sabra.6.exact}$ \\
\bottomrule
\end{tabular}}
\end{table*}

\subsection{Further families and the pre-registered claims}\label{sec:further}\label{sec:v4conf}\label{sec:v3conf}
The further families are in Table~\ref{tab:further} (details in \ref{app:further}). R2 won $\num{v3.total.wins}$ of
$\num{v3.total.n}$ results of its confirmation; R3's claims are in Table~\ref{tab:v4claims}.

\section{Computational cost}\label{sec:cost}
With $n$ training values, $L$ candidate delays of which $D$ are selected, and $M=12$ fields of $K$ splats, each with
$p_D=(D+1)(D+2)/2$ coefficients, blended $n_b=4$ at a time and refined in at most $R$ rounds (\ld{}'s
notation~\cite{valete2026chaossplat}), the steps of \S\ref{sec:core} cost
\begin{align}
T_{\mathrm{sel}}&=O(L\,n\log n),\nonumber\\
T_{\mathrm{pool}}&=O\big(MR\,n(\log K+n_bp_D^2)+MKp_D^3\big),\label{eq:cost}\\
t_{\mathrm{pred}}&=O\big(M(\log K+n_bp_D)\big),\nonumber\\
S&=MK(D+1+p_D)+\textrm{hinges}=O(n\,p_D).\nonumber
\end{align}
$T_{\mathrm{sel}}$ is at most six greedy rounds of a local-linear fit ($k=20$) per candidate delay, each a $k$-d tree
over the $n$ windows and a query per validation point; $T_{\mathrm{pool}}$ is \ld{}'s compact training on $D$ inputs,
for each of the $M$ fields; a prediction is $M$ tree queries and local quadratics and a median; $S$ is the numbers
stored. Each splat holds about $P$ training points, so $K\approx n/P$ and the storage grows as $n$. The dimension $d$
enters only through $L=\max(25,d+5)$ in $T_{\mathrm{sel}}$; every other term depends on $D$. The noise gate adds wider
pools and the local methods, a constant factor, and only above 1000 rounding floors. For comparison, the local
polynomial and the S-map on the selected delays cost $O(n\log n+GV(\log n+kp_\ell^2))$ to tune over $G$ settings on
$V$ validation points, $O(\log n+kp_\ell^2)$ per prediction and $n$ numbers; a network of depth $\ell$ and width $W$
trained for $E$ steps costs $O(En\ell W^2)$, and $O(\ell W^2)$ per prediction and in storage.

\begin{figure*}[t]
\centering
\includegraphics[width=\textwidth]{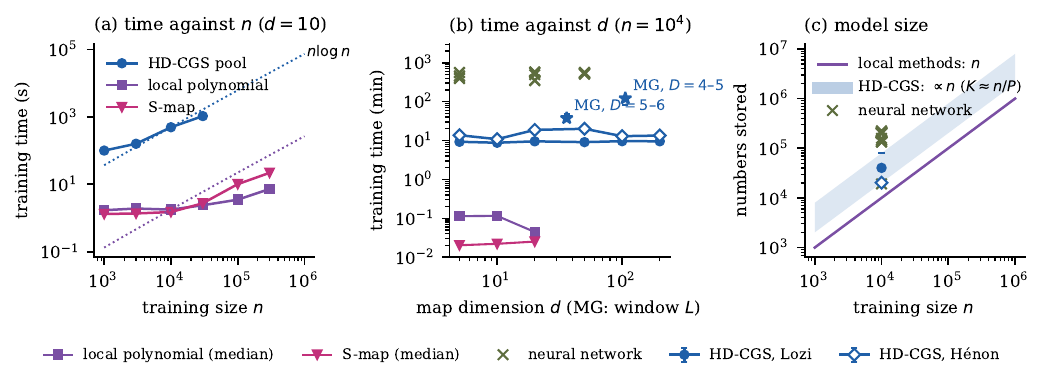}
\caption{Measured cost (one CPU thread; stored runs, nothing refitted). (a)~Training time against $n$ on Lozi, $d=10$
(development initial condition, the two true delays given): \hd{}'s pool without crease occlusion (the same
twelve fields; occlusion acts only at prediction) up to $3\times10^4$, and the local polynomial and the S-map on the same delays, tuned over their validation grids, up to $3\times10^5$; dotted: $n\log n$,
anchored at $n=10^4$. (b)~Training time against $d$ at $n=10^4$: \hd{} on the confirmation units (median and range of
the three initial conditions; delay selection and the pool), Mackey--Glass (MG) at its window $L$ with its $D$ selected
delays; the local polynomial and the S-map on the selected delays (medians of earlier runs at the same $n$) and the neural network (crosses). The runs
used several machines, so differences under about a factor of 1.5 are not meaningful. (c)~Numbers stored: the local
methods keep the $n$ training values; \hd{}'s twelve fields at $n=10^4$ (development runs on two delays; markers:
medians of the splats' centres, widths and coefficients, bars up to the most splats with two hinges each), the band its
linear growth; crosses: the selected networks' weights.}
\label{fig:cost}
\end{figure*}

\paragraph{Training time} On Lozi with $d=10$, the pool's training time grew from $\num{cost.n.hd.1e3}$ minutes at
$n=10^3$ to $\num{cost.n.hd.3e4}$ at $3\times10^4$, as $n^{\num{cost.n.hd.exp}}$ over the last decade, within the
$n\log n$ of Eq.~\eqref{eq:cost}; the local polynomial and the S-map took $\num{cost.n.lp.1e3}$ and
$\num{cost.n.sm.1e3}$ seconds at $n=10^3$ and $\num{cost.n.lp.3e5}$ and $\num{cost.n.sm.3e5}$ at $3\times10^5$
(Fig.~\ref{fig:cost}a). At $n=10^4$ the training time does not grow with $d$: a median of $\num{cost.d.lozi.min}$ to
$\num{cost.d.lozi.max}$ minutes per unit on the Lozi maps and $\num{cost.d.henon.min}$ to $\num{cost.d.henon.max}$ on
the H\'enon maps from $d=5$ to $200$, while $L$ grows from 25 to 205. It grows with $D$, as $p_D$ in
Eq.~\eqref{eq:cost} implies: on Mackey--Glass, with four to six delays, $\num{cost.mg.min}$ to $\num{cost.mg.max}$
minutes (Fig.~\ref{fig:cost}b). The local methods take seconds (medians $\num{cost.d.lp.med}$ and
$\num{cost.d.sm.med}$\,s; the local polynomial up to $\num{cost.d.lp.max}$ minutes where its grid was extended), the
network $\num{cost.nn.min}$ to $\num{cost.nn.max}$ hours.

\paragraph{Memory} \hd{} is not a compression method. Its twelve fields held $\num{cost.mem.splats.min}$ to
$\num{cost.mem.splats.max}$ splats in all at $n=10^4$ (on two delays, $\num{cost.mem.dev}$ development runs), that is
$\num{cost.mem.min}$ to $\num{cost.mem.max}$ numbers, $\num{cost.mem.ratio.min}$ to $\num{cost.mem.ratio.max}$ times
the $n$ values a local method keeps, and the selected networks $\num{cost.nn.params.min}$ to
$\num{cost.nn.params.max}$ weights (Fig.~\ref{fig:cost}c). Where memory matters, \ld{}'s compact mode is the one
that saves it~\cite{valete2026chaossplat}.

\section{Discussion}\label{sec:discussion}
\hd{}'s components have precedents: local model trees~\cite{nelles1996basis}, sparse
regression~\cite{brunton2016discovering}, reservoir computers~\cite{pathak2018model} and neural networks forecast the
same systems, and additive models, hinges and phase unwrapping are classical. What it adds is their assembly around
one question, which few inputs the update uses and where it bends, answered from the data: the user states the type
of data (scalar series, lattice with its stencil, angle observable, network state, or flow with its sampling step), and
the inputs, components, hinges and kink positions are chosen on validation. Which component does the work differs by
family: on the generalised Lozi maps, delay selection takes the error from $2.6\times10^{-1}$ to about $10^{-5}$ and the
hinges, the support cap, the pool and crease occlusion take it to the floor (Table~\ref{tab:v2ablation}); on the
generalised H\'enon map and the Mackey--Glass equation, which have no kink, a pre-registered ablation found that
selection does nearly all of it and every later step changes the error by at most $\num{abl.later.pct}\%$
(Table~\ref{tab:ablfam}); on the shell
model, fitting through the integrator lengthens the valid time from 4.3--4.8 to 12.3--12.5 Lyapunov times
(Table~\ref{tab:v3flows}); on the networks, the aggregate components bring the error from above $10^{-4}$ to within
twice the exact map's on $\num{v41.net.near}$ of $\num{v41.net.n}$ units (Table~\ref{tab:v4gcm}); on the Chua chain, the located hinges add to the splat field
(Table~\ref{tab:v4chua}).

The fitted fields can be read: the delays they select, their splat centres and the creases they locate show where a
map is smooth and where it kinks (Figs.~\ref{fig:overview}c and~\ref{fig:chua}a). A ReLU neural network is itself a
continuous piecewise-affine map of its inputs~\cite{arora2018understanding}, with creases where its units switch on or
off. Fitted to the maps between a network's layers, hinged splat fields could locate those creases in the network's
high-dimensional internal space and display what it has learned, as a screen makes visible what a computer's circuits
compute; this is the subject of forthcoming work.

\section{Limitations}\label{sec:limits}
Maps whose updates need many different or nonlinear sums of their inputs are outside what \hd{} offers, and the user
must state the type of data, which decides the components tried. Weak delays defeat selection: on obliquely kinked delay
maps with $D=3$--5 active delays (constructed for a declared extension) it missed a true delay on all $\num{e5.n}$ units and stayed at
\num{e5.v3.min}--\num{e5.v3.max} against a floor of \num{e5.exact}; it was best or within 5\% on $\num{e5.wins}$, but
its median advantage fell from $\num{e5.med.3}$ ($D=3$) to $\num{e5.med.5}$ ($D=5$), the reverse of the declared
prediction, which assumed the right inputs. On measured data it did not lead: the local polynomial was
$\num{v3.laser.ratio}$ times more accurate on the Santa Fe laser, a noisy 8-bit record of a smooth flow without kinks,
where neither sparse delays nor hinges have structure to exploit, and every method tied on the experimental pendulums.
Crease occlusion assumes creases: on two smooth Mackey--Glass units the rule without it was more accurate
(\S\ref{sec:maps}). \hd{} trains in minutes where the local methods take seconds, and it stores more numbers than the
training series (\S\ref{sec:cost}). Most of the systems are synthetic and noise-free; noise is studied on the
generalised maps only (Table~\ref{tab:further}).

\section{Conclusion}\label{sec:conclusion}
Where a high-dimensional chaotic map updates from few inputs, \hd{} finds them and learns the update to the
precision of the data: on the generalised Lozi maps up to $d=200$ to errors of at most $\num{v2.lozi.worst}$, on
$\num{v41.net.near}$ of $\num{v41.net.n}$ units of globally coupled networks to within twice the exact map's error,
and on a chain of Chua circuits to about two thirds of the exact solver's valid time. Its error
analysis says why local methods stall at kinks, and its fields show where a map is smooth and where it bends.

\FloatBarrier 

\section*{CRediT authorship contribution statement}
\textbf{Daniel Ortiz Valete:} Conceptualization, Software, Writing. \textbf{Gonzalo Travieso:} Supervision, Writing -- review \& editing.
\textbf{Odemir Martinez Bruno:} Supervision, Writing -- review \& editing.

\section*{Declaration of competing interest}
The authors declare that they have no known competing financial interests or personal relationships that could have
appeared to influence the work reported in this paper.


\section*{Acknowledgements}
D. O. Valete acknowledges funding from the Higher Education Personnel Improvement Coordination (CAPES) (\#88887.365931.2026-00), G. Travieso from the São Paulo Research
Foundation (FAPESP) (\#2026/15159-5), O. M. Bruno from FAPESP (\#2026/15159-5 and \#2025/27044-5) and Brazilian National Council for Scientific and Technological Development
(CNPq) (\#305610/2022-8).

\bibliographystyle{elsarticle-num}
\bibliography{refs}

\clearpage

\appendix
\counterwithin*{table}{section}
\counterwithin*{figure}{section}
\renewcommand{\thetable}{\Alph{section}.\arabic{table}}
\renewcommand{\thefigure}{\Alph{section}.\arabic{figure}}
\section{Glossary}\label{app:glossary}
{\footnotesize\setlength{\parindent}{0pt}\setlength{\parskip}{1pt}
\textbf{Unit:} one system at one training size and one initial condition (IC); \emph{fresh}: generated after the
rule was frozen.
\textbf{R1, R2, R3:} the three frozen stages of the rule (Table~\ref{tab:stages}), called the first, second and
final rule in tables and figures.
\textbf{Win:} a one-step test MSE (on flows, a VPT) within 5\% of the best.
\textbf{Exact map, exact solver:} the true map, or the integrator that generated the data at the same step, applied to
the same float32 inputs; its error is the \emph{floor} (\S\ref{sec:protocol}). That integrator is not the continuous
flow: against a step \num{ft.fine} times finer its mean squared error per sample is \num{ft.shell} (shell model),
about \num{ft.l96} (Lorenz-96, pooled over \num{ft.l96.traj} trajectories; \num{ft.l96.lo}--\num{ft.l96.hi} on most
single ones) and \num{ft.chua} (Chua chain) times the rounding floor. The
extended-precision data are exact to their float32 values: recomputing up to \num{prec.steps} consecutive steps of each
of \num{prec.systems} generators from the same state in 50-digit arithmetic leaves \num{prec.identical}\% of the stored values
unchanged. Every model is trained and scored on the same integrated data.
\textbf{Rounding floor of a series:} the mean of $\mathrm{spacing}(y)^2/12$ over its float32 targets (step~3).
\textbf{VPT:} valid prediction time, in Lyapunov times, until the normalised closed-loop error exceeds 0.5.
\textbf{Kink:} a set where a continuous map's gradient jumps. \textbf{Hinge, crease:} the term
$\kappa\,\psi(n^\top u-c)$ of Eq.~\eqref{eq:hinge} and the set where it bends.
\textbf{Crease occlusion:} leaving out of the blend a splat that a neighbour's crease separates from the query
(step~2). \textbf{Pool, filtered median:} the twelve fits of step~2 and their pointwise median over the fits within ten
times the best validation error.
\textbf{Noise gate:} step~3, which tries further candidates when the validation error exceeds 1000 rounding floors.
\textbf{LP, S-map:} the Farmer--Sidorowich local polynomial~\cite{farmer1987predicting} and the
S-map~\cite{sugihara1994nonlinear}; subscript sel: on \hd{}'s selected delays.
\textbf{LOLIMOT, LOLIMOT-Q:} local linear and local quadratic model trees~\cite{nelles1996basis}.
\textbf{NG-RC:} next-generation reservoir computing~\cite{gauthier2021next}. \textbf{SINDy:} sparse identification of
nonlinear dynamics~\cite{brunton2016discovering}.
\textbf{Controls, no-harm units:} in R3's confirmation, units on which R3 had to stay within 5\% of R2, and further units on
which its error could be at most 1.05 times R2's (Table~\ref{tab:v4claims}).\par}

\onecolumn
\section{Supplementary figures and tables}\label{app:units}
\noindent\begin{minipage}{\textwidth}
\captionsetup{type=table}
\centering
\caption{The frozen rule on every fresh initial condition of the generalised maps and Mackey--Glass ($n=10^4$): one-step
test MSE. Bold: within 5\% of the best in the row. The network was run on the 21 units it was declared for.}
\label{tab:v2units}
\adjustbox{max width=\linewidth, max totalheight=0.56\textheight}{
\begin{tabular}{llc lllllll}
\toprule
System & $d$ & IC & \hd{} & w/o occlusion & LP$_\mathrm{sel}$ & S-map$_\mathrm{sel}$ & LOLIMOT & LOLIMOT-Q & network\\
\midrule
Lozi & 5 & 20 & \best{$9.0\times10^{-16}$} & \best{$9.0\times10^{-16}$} & $1.9\times10^{-5}$ & $3.6\times10^{-6}$ & $1.4\times10^{-10}$ & $7.5\times10^{-10}$ & $1.7\times10^{-7}$\\
Lozi & 5 & 21 & \best{$1.4\times10^{-15}$} & \best{$1.4\times10^{-15}$} & $1.7\times10^{-6}$ & $1.2\times10^{-6}$ & $7.3\times10^{-10}$ & $2.4\times10^{-9}$ & $2.0\times10^{-7}$\\
Lozi & 5 & 22 & \best{$1.4\times10^{-15}$} & $2.1\times10^{-15}$ & $2.1\times10^{-6}$ & $1.8\times10^{-6}$ & $3.9\times10^{-10}$ & $6.0\times10^{-10}$ & $1.6\times10^{-7}$\\
Lozi & 10 & 20 & \best{$9.4\times10^{-16}$} & $1.4\times10^{-11}$ & $1.2\times10^{-6}$ & $1.8\times10^{-6}$ & $5.7\times10^{-8}$ & $3.1\times10^{-10}$ & --\\
Lozi & 10 & 21 & \best{$9.7\times10^{-16}$} & \best{$9.9\times10^{-16}$} & $1.6\times10^{-6}$ & $1.3\times10^{-6}$ & $6.7\times10^{-11}$ & $2.8\times10^{-10}$ & --\\
Lozi & 10 & 22 & \best{$9.2\times10^{-16}$} & \best{$9.3\times10^{-16}$} & $1.3\times10^{-6}$ & $1.2\times10^{-6}$ & $3.2\times10^{-11}$ & $3.1\times10^{-9}$ & --\\
Lozi & 20 & 20 & \best{$1.0\times10^{-15}$} & $4.9\times10^{-8}$ & $3.1\times10^{-6}$ & $2.3\times10^{-6}$ & $7.3\times10^{-10}$ & $2.4\times10^{-9}$ & $1.7\times10^{-7}$\\
Lozi & 20 & 21 & \best{$1.0\times10^{-15}$} & $3.6\times10^{-15}$ & $5.9\times10^{-6}$ & $1.1\times10^{-6}$ & $1.2\times10^{-9}$ & $1.8\times10^{-10}$ & $1.4\times10^{-7}$\\
Lozi & 20 & 22 & \best{$1.1\times10^{-15}$} & \best{$1.0\times10^{-15}$} & $1.5\times10^{-6}$ & $1.6\times10^{-6}$ & $5.0\times10^{-11}$ & $9.0\times10^{-11}$ & $1.3\times10^{-7}$\\
Lozi & 50 & 20 & \best{$1.1\times10^{-15}$} & \best{$1.1\times10^{-15}$} & $1.6\times10^{-6}$ & $1.5\times10^{-6}$ & $1.6\times10^{-11}$ & $4.4\times10^{-11}$ & $1.2\times10^{-7}$\\
Lozi & 50 & 21 & \best{$1.0\times10^{-15}$} & $1.5\times10^{-10}$ & $1.1\times10^{-6}$ & $2.3\times10^{-6}$ & $6.4\times10^{-11}$ & $2.8\times10^{-9}$ & $1.3\times10^{-7}$\\
Lozi & 50 & 22 & \best{$3.7\times10^{-15}$} & $1.8\times10^{-8}$ & $3.6\times10^{-6}$ & $1.3\times10^{-6}$ & $9.1\times10^{-11}$ & $1.2\times10^{-10}$ & $1.8\times10^{-7}$\\
Lozi & 100 & 20 & \best{$9.0\times10^{-16}$} & $5.4\times10^{-11}$ & $2.4\times10^{-6}$ & $1.2\times10^{-6}$ & $4.1\times10^{-12}$ & $1.2\times10^{-10}$ & --\\
Lozi & 100 & 21 & \best{$1.7\times10^{-15}$} & $8.1\times10^{-11}$ & $2.2\times10^{-6}$ & $1.2\times10^{-6}$ & $4.3\times10^{-11}$ & $2.5\times10^{-10}$ & --\\
Lozi & 100 & 22 & \best{$1.1\times10^{-15}$} & $6.3\times10^{-9}$ & $9.1\times10^{-7}$ & $1.5\times10^{-6}$ & $8.3\times10^{-11}$ & $3.4\times10^{-9}$ & --\\
Lozi & 200 & 20 & \best{$4.1\times10^{-15}$} & $5.4\times10^{-8}$ & $3.5\times10^{-6}$ & $2.2\times10^{-6}$ & $7.1\times10^{-9}$ & $1.9\times10^{-9}$ & --\\
Lozi & 200 & 21 & \best{$2.7\times10^{-15}$} & $7.3\times10^{-15}$ & $5.5\times10^{-6}$ & $2.4\times10^{-6}$ & $2.4\times10^{-10}$ & $2.1\times10^{-10}$ & --\\
Lozi & 200 & 22 & \best{$9.2\times10^{-16}$} & $2.2\times10^{-14}$ & $1.2\times10^{-6}$ & $1.7\times10^{-6}$ & $8.0\times10^{-13}$ & $5.2\times10^{-10}$ & --\\
H\'enon & 5 & 20 & \best{$6.0\times10^{-15}$} & \best{$6.0\times10^{-15}$} & \best{$6.0\times10^{-15}$} & $1.1\times10^{-6}$ & $4.9\times10^{-10}$ & $6.5\times10^{-15}$ & $1.9\times10^{-7}$\\
H\'enon & 5 & 21 & \best{$6.0\times10^{-15}$} & \best{$6.0\times10^{-15}$} & \best{$6.0\times10^{-15}$} & $9.0\times10^{-7}$ & $3.4\times10^{-10}$ & $6.5\times10^{-15}$ & $1.1\times10^{-7}$\\
H\'enon & 5 & 22 & \best{$6.1\times10^{-15}$} & \best{$6.1\times10^{-15}$} & \best{$6.1\times10^{-15}$} & $7.2\times10^{-7}$ & $1.6\times10^{-10}$ & $6.6\times10^{-15}$ & $1.9\times10^{-7}$\\
H\'enon & 10 & 20 & \best{$6.1\times10^{-15}$} & \best{$6.1\times10^{-15}$} & \best{$6.1\times10^{-15}$} & $8.6\times10^{-7}$ & $4.4\times10^{-10}$ & $6.5\times10^{-15}$ & --\\
H\'enon & 10 & 21 & \best{$6.1\times10^{-15}$} & \best{$6.1\times10^{-15}$} & \best{$6.1\times10^{-15}$} & $8.9\times10^{-7}$ & $1.4\times10^{-10}$ & $6.5\times10^{-15}$ & --\\
H\'enon & 10 & 22 & \best{$6.1\times10^{-15}$} & \best{$6.1\times10^{-15}$} & \best{$6.1\times10^{-15}$} & $7.0\times10^{-7}$ & $3.9\times10^{-10}$ & $6.6\times10^{-15}$ & --\\
H\'enon & 20 & 20 & \best{$6.1\times10^{-15}$} & \best{$6.1\times10^{-15}$} & \best{$6.1\times10^{-15}$} & $5.5\times10^{-7}$ & $1.4\times10^{-10}$ & $6.5\times10^{-15}$ & $1.3\times10^{-7}$\\
H\'enon & 20 & 21 & \best{$6.1\times10^{-15}$} & \best{$6.1\times10^{-15}$} & \best{$6.1\times10^{-15}$} & $8.3\times10^{-7}$ & $3.6\times10^{-10}$ & $6.6\times10^{-15}$ & $1.4\times10^{-7}$\\
H\'enon & 20 & 22 & \best{$6.1\times10^{-15}$} & \best{$6.1\times10^{-15}$} & \best{$6.1\times10^{-15}$} & $8.5\times10^{-7}$ & $1.5\times10^{-10}$ & $6.6\times10^{-15}$ & $1.2\times10^{-7}$\\
H\'enon & 50 & 20 & \best{$6.0\times10^{-15}$} & \best{$6.0\times10^{-15}$} & \best{$6.0\times10^{-15}$} & $1.1\times10^{-6}$ & $1.8\times10^{-10}$ & $6.5\times10^{-15}$ & $3.6\times10^{-7}$\\
H\'enon & 50 & 21 & \best{$6.0\times10^{-15}$} & \best{$6.0\times10^{-15}$} & \best{$6.0\times10^{-15}$} & $1.1\times10^{-6}$ & $1.7\times10^{-10}$ & $6.6\times10^{-15}$ & $1.1\times10^{-7}$\\
H\'enon & 50 & 22 & \best{$6.0\times10^{-15}$} & \best{$6.0\times10^{-15}$} & \best{$6.0\times10^{-15}$} & $7.9\times10^{-7}$ & $3.6\times10^{-10}$ & $6.5\times10^{-15}$ & $1.0\times10^{-7}$\\
H\'enon & 100 & 20 & \best{$6.1\times10^{-15}$} & \best{$6.1\times10^{-15}$} & \best{$6.1\times10^{-15}$} & $7.3\times10^{-7}$ & $3.7\times10^{-10}$ & $6.6\times10^{-15}$ & --\\
H\'enon & 100 & 21 & \best{$6.1\times10^{-15}$} & \best{$6.1\times10^{-15}$} & \best{$6.1\times10^{-15}$} & $8.6\times10^{-7}$ & $1.5\times10^{-10}$ & $6.6\times10^{-15}$ & --\\
H\'enon & 100 & 22 & \best{$6.1\times10^{-15}$} & \best{$6.1\times10^{-15}$} & \best{$6.1\times10^{-15}$} & $7.0\times10^{-7}$ & $1.4\times10^{-10}$ & $6.5\times10^{-15}$ & --\\
H\'enon & 200 & 20 & \best{$6.0\times10^{-15}$} & \best{$6.0\times10^{-15}$} & \best{$6.0\times10^{-15}$} & $9.6\times10^{-7}$ & $4.6\times10^{-10}$ & $6.4\times10^{-15}$ & --\\
H\'enon & 200 & 21 & \best{$6.1\times10^{-15}$} & \best{$6.1\times10^{-15}$} & \best{$6.1\times10^{-15}$} & $5.9\times10^{-7}$ & $1.5\times10^{-10}$ & $6.6\times10^{-15}$ & --\\
H\'enon & 200 & 22 & \best{$6.1\times10^{-15}$} & \best{$6.1\times10^{-15}$} & \best{$6.1\times10^{-15}$} & $8.1\times10^{-7}$ & $1.3\times10^{-10}$ & $6.6\times10^{-15}$ & --\\
Mackey--Glass & 30 & 20 & \best{$3.0\times10^{-12}$} & \best{$3.0\times10^{-12}$} & $1.4\times10^{-10}$ & $4.9\times10^{-9}$ & $1.9\times10^{-8}$ & $8.8\times10^{-9}$ & --\\
Mackey--Glass & 30 & 21 & \best{$2.0\times10^{-13}$} & \best{$2.0\times10^{-13}$} & $1.6\times10^{-10}$ & $4.8\times10^{-9}$ & $2.5\times10^{-9}$ & $1.9\times10^{-10}$ & --\\
Mackey--Glass & 30 & 22 & \best{$3.4\times10^{-12}$} & \best{$3.4\times10^{-12}$} & $2.2\times10^{-10}$ & $4.6\times10^{-9}$ & $1.8\times10^{-8}$ & $9.1\times10^{-9}$ & --\\
Mackey--Glass & 100 & 20 & $3.7\times10^{-10}$ & \best{$3.2\times10^{-10}$} & $5.3\times10^{-10}$ & $6.7\times10^{-9}$ & $2.3\times10^{-8}$ & $3.7\times10^{-10}$ & $3.8\times10^{-8}$\\
Mackey--Glass & 100 & 21 & \best{$6.9\times10^{-12}$} & \best{$6.9\times10^{-12}$} & $5.1\times10^{-10}$ & $8.0\times10^{-9}$ & $3.2\times10^{-9}$ & $6.9\times10^{-9}$ & $4.2\times10^{-8}$\\
Mackey--Glass & 100 & 22 & $1.4\times10^{-10}$ & \best{$7.0\times10^{-11}$} & $3.6\times10^{-10}$ & $9.0\times10^{-9}$ & $1.9\times10^{-8}$ & $7.0\times10^{-9}$ & $5.3\times10^{-8}$\\
\bottomrule
\end{tabular}
}

\vspace{10pt}
\caption{The final rule's controls and no-harm units (the rerun, fresh): test MSE (valid time on Lorenz-96) of the second rule and the final rule, whether the
noise gate opened and what the final rule chose.}
\label{tab:v4ctrl}
\adjustbox{max width=\linewidth, max totalheight=0.27\textheight}{
\begin{tabular}{ll c ll c l l}
\toprule
Unit & role & IC & second rule & final rule & final/second & gate & choice\\
\midrule
Lorenz-96 ($d=40$), VPT & control & 50 & $14.07$ & $14.07$ & $1.000$ & shut & second rule\\
Lorenz-96 ($d=40$), VPT & control & 51 & $13.96$ & $13.96$ & $1.000$ & shut & second rule\\
Lozi, $d=20$ & control & 50 & $9.3\times10^{-16}$ & $9.3\times10^{-16}$ & $1.000$ & shut & second rule\\
Lozi, $d=20$ & control & 51 & $9.7\times10^{-16}$ & $9.7\times10^{-16}$ & $1.000$ & shut & second rule\\
Lozi, $d=100$ & control & 50 & $1.4\times10^{-15}$ & $1.4\times10^{-15}$ & $1.000$ & shut & second rule\\
Lozi, $d=100$ & control & 51 & $9.3\times10^{-16}$ & $9.3\times10^{-16}$ & $1.000$ & shut & second rule\\
H\'enon, $d=20$ & control & 50 & $6.1\times10^{-15}$ & $6.1\times10^{-15}$ & $1.000$ & shut & second rule\\
H\'enon, $d=20$ & control & 51 & $6.0\times10^{-15}$ & $6.0\times10^{-15}$ & $1.000$ & shut & second rule\\
H\'enon, $d=100$ & control & 50 & $6.0\times10^{-15}$ & $6.0\times10^{-15}$ & $1.000$ & shut & second rule\\
H\'enon, $d=100$ & control & 51 & $6.0\times10^{-15}$ & $6.0\times10^{-15}$ & $1.000$ & shut & second rule\\
Mackey--Glass, $\tau=100$ & no harm & 50 & $5.0\times10^{-10}$ & $5.0\times10^{-10}$ & $1.000$ & open & second rule\\
Lorenz-96, $x_1$ & no harm & 50 & $4.1\times10^{-2}$ & $3.3\times10^{-3}$ & $0.082$ & open & S-map (window)\\
Lorenz-96, $x_1$ & no harm & 51 & $1.2\times10^{-2}$ & $4.1\times10^{-3}$ & $0.342$ & open & LP (window)\\
kinked delay map, $D=3$ & no harm & 50 & $3.4\times10^{-6}$ & $3.4\times10^{-6}$ & $1.000$ & open & second rule\\
kinked delay map, $D=3$ & no harm & 51 & $3.4\times10^{-6}$ & $3.4\times10^{-6}$ & $1.000$ & open & second rule\\
kinked delay map, $D=4$ & no harm & 50 & $7.2\times10^{-5}$ & $7.2\times10^{-5}$ & $1.000$ & open & second rule\\
kinked delay map, $D=4$ & no harm & 51 & $3.7\times10^{-4}$ & $3.7\times10^{-4}$ & $1.000$ & open & second rule\\
kinked delay map, $D=5$ & no harm & 50 & $2.1\times10^{-3}$ & $7.9\times10^{-4}$ & $0.378$ & open & LP$_\mathrm{sel}$\\
kinked delay map, $D=5$ & no harm & 51 & $1.3\times10^{-3}$ & $1.3\times10^{-3}$ & $1.000$ & open & second rule\\
\bottomrule
\end{tabular}
}
\end{minipage}\par
\addvspace{10pt}

\noindent\begin{minipage}{\textwidth}
\captionsetup{type=figure}
\centering
\includegraphics[width=0.82\textwidth]{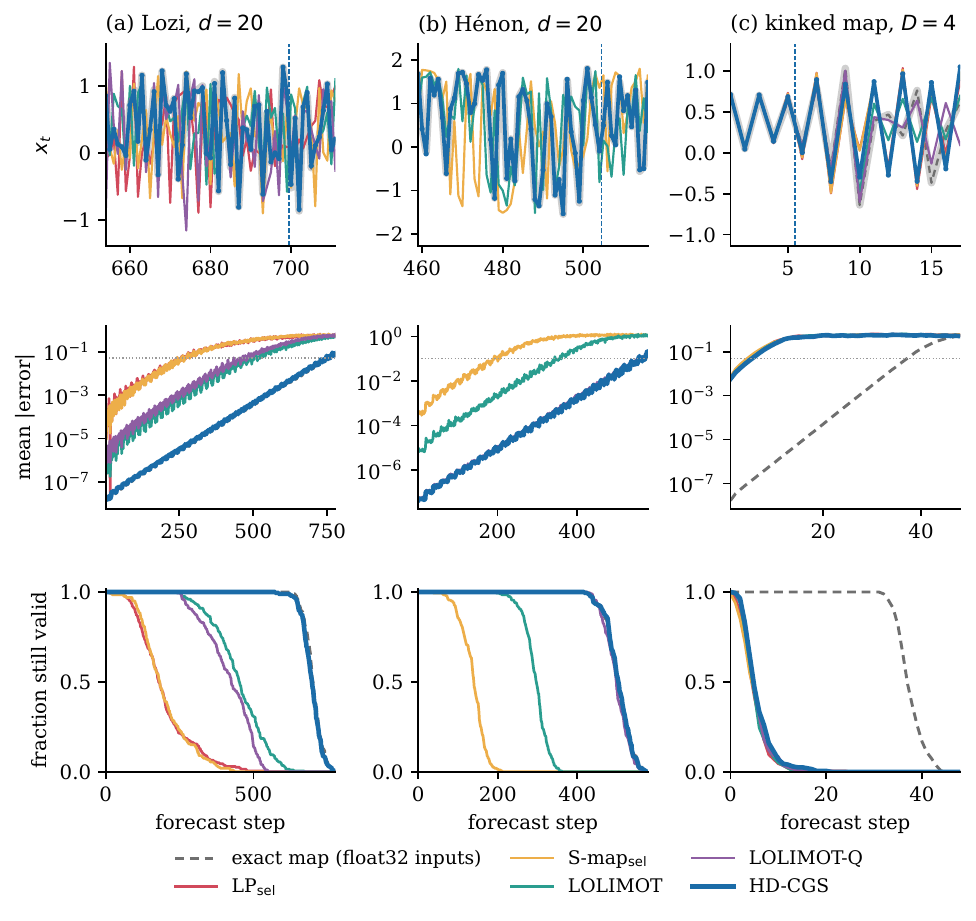}
\caption{Closed-loop forecasts on three fresh confirmation units (two controls and one no-harm unit), from 200 evenly spaced test windows with float32
feedback, until every model has lost every window: \hd{} (R2), the four baselines on \hd{}'s delays and the
exact map on the float32 inputs. Row~1: one window (\hd{}'s median valid horizon), the truth as a wide grey band.
Row~2: mean absolute error at each step (dotted: the validity threshold, 10\% of the series' standard deviation).
Row~3: the fraction of windows whose forecast has stayed within the threshold.}
\label{fig:rollouts}
\end{minipage}\par
\addvspace{10pt}

\noindent\begin{minipage}{\textwidth}
\captionsetup{type=table}
\centering
\caption{R2 under observation noise (fresh ICs 30--31, $n=10^4$): one-step MSE against the clean next value, from
noisy inputs; R1 on the same series; whether the wide pool and state cleaning were chosen on validation. Bold:
within 5\% of the best model (R1 not counted).}
\label{tab:v3noise}
{\setlength{\tabcolsep}{4pt}\fitwidth{
\begin{tabular}{lccc l ll llll cc}
\toprule
Map & $d$ & IC & $\sigma$ & exact map, noisy inputs & second rule & first rule & LP$_\mathrm{sel}$ & S-map$_\mathrm{sel}$ & LOLIMOT & LOLIMOT-Q & wide pool & cleaning\\
\midrule
Lozi & 5 & 30 & 0.01 & $5.9\times10^{-5}$ & \best{$5.9\times10^{-5}$} & $7.3\times10^{-5}$ & $7.2\times10^{-5}$ & $7.0\times10^{-5}$ & \best{$6.0\times10^{-5}$} & \best{$6.0\times10^{-5}$} & yes & no\\
Lozi & 5 & 31 & 0.01 & $5.9\times10^{-5}$ & \best{$5.9\times10^{-5}$} & $7.1\times10^{-5}$ & $7.0\times10^{-5}$ & $7.0\times10^{-5}$ & \best{$5.9\times10^{-5}$} & \best{$5.9\times10^{-5}$} & yes & no\\
Lozi & 20 & 30 & 0.01 & $5.7\times10^{-5}$ & \best{$5.8\times10^{-5}$} & $6.8\times10^{-5}$ & $7.0\times10^{-5}$ & $6.9\times10^{-5}$ & \best{$5.8\times10^{-5}$} & \best{$5.8\times10^{-5}$} & yes & no\\
Lozi & 20 & 31 & 0.01 & $5.9\times10^{-5}$ & \best{$6.0\times10^{-5}$} & $6.8\times10^{-5}$ & $7.1\times10^{-5}$ & $7.1\times10^{-5}$ & \best{$6.0\times10^{-5}$} & \best{$6.0\times10^{-5}$} & yes & no\\
H\'enon & 5 & 30 & 0.01 & $5.4\times10^{-4}$ & \best{$4.2\times10^{-4}$} & $5.4\times10^{-4}$ & $5.6\times10^{-4}$ & $5.7\times10^{-4}$ & $5.4\times10^{-4}$ & $5.3\times10^{-4}$ & yes & yes\\
H\'enon & 5 & 31 & 0.01 & $5.5\times10^{-4}$ & \best{$4.1\times10^{-4}$} & $5.5\times10^{-4}$ & $5.5\times10^{-4}$ & $5.8\times10^{-4}$ & $5.6\times10^{-4}$ & $5.5\times10^{-4}$ & yes & yes\\
H\'enon & 20 & 30 & 0.01 & $5.2\times10^{-4}$ & \best{$4.1\times10^{-4}$} & $5.2\times10^{-4}$ & $5.2\times10^{-4}$ & $5.5\times10^{-4}$ & $5.2\times10^{-4}$ & $5.2\times10^{-4}$ & yes & yes\\
H\'enon & 20 & 31 & 0.01 & $5.3\times10^{-4}$ & \best{$4.2\times10^{-4}$} & $5.3\times10^{-4}$ & $5.3\times10^{-4}$ & $5.6\times10^{-4}$ & $5.4\times10^{-4}$ & $5.3\times10^{-4}$ & no & yes\\
Lozi & 5 & 30 & 0.001 & $5.8\times10^{-7}$ & \best{$5.9\times10^{-7}$} & $6.3\times10^{-7}$ & $2.1\times10^{-6}$ & $2.4\times10^{-6}$ & \best{$6.0\times10^{-7}$} & \best{$6.0\times10^{-7}$} & yes & no\\
Lozi & 5 & 31 & 0.001 & $5.8\times10^{-7}$ & \best{$5.8\times10^{-7}$} & $6.2\times10^{-7}$ & $2.2\times10^{-6}$ & $2.3\times10^{-6}$ & \best{$6.0\times10^{-7}$} & \best{$5.9\times10^{-7}$} & yes & no\\
Lozi & 20 & 30 & 0.001 & $5.8\times10^{-7}$ & \best{$5.9\times10^{-7}$} & $6.1\times10^{-7}$ & $2.2\times10^{-6}$ & $2.2\times10^{-6}$ & \best{$5.9\times10^{-7}$} & \best{$6.0\times10^{-7}$} & yes & no\\
Lozi & 20 & 31 & 0.001 & $5.8\times10^{-7}$ & \best{$6.0\times10^{-7}$} & $6.3\times10^{-7}$ & $2.3\times10^{-6}$ & $2.9\times10^{-6}$ & \best{$6.0\times10^{-7}$} & \best{$6.0\times10^{-7}$} & yes & no\\
H\'enon & 5 & 30 & 0.001 & $5.4\times10^{-6}$ & \best{$5.4\times10^{-6}$} & $5.4\times10^{-6}$ & \best{$5.4\times10^{-6}$} & $8.2\times10^{-6}$ & \best{$5.6\times10^{-6}$} & \best{$5.4\times10^{-6}$} & yes & no\\
H\'enon & 5 & 31 & 0.001 & $5.3\times10^{-6}$ & \best{$5.4\times10^{-6}$} & $5.4\times10^{-6}$ & \best{$5.3\times10^{-6}$} & $8.8\times10^{-6}$ & \best{$5.6\times10^{-6}$} & \best{$5.3\times10^{-6}$} & yes & no\\
H\'enon & 20 & 30 & 0.001 & $5.3\times10^{-6}$ & \best{$5.3\times10^{-6}$} & $5.3\times10^{-6}$ & \best{$5.3\times10^{-6}$} & $8.2\times10^{-6}$ & \best{$5.5\times10^{-6}$} & \best{$5.3\times10^{-6}$} & no & no\\
H\'enon & 20 & 31 & 0.001 & $5.2\times10^{-6}$ & \best{$5.3\times10^{-6}$} & $5.3\times10^{-6}$ & \best{$5.3\times10^{-6}$} & $8.3\times10^{-6}$ & $5.6\times10^{-6}$ & \best{$5.3\times10^{-6}$} & yes & no\\
\bottomrule
\end{tabular}
}}
\end{minipage}\par
\addvspace{10pt}

\noindent\begin{minipage}{\textwidth}
\captionsetup{type=table}
\centering
\caption{The coupled map lattice from a fresh initial condition: one-step test MSE and valid prediction time (mean
$\pm$ standard error over 40 test trajectories), every model trained on the same $2\times10^5$ stencil rows.}
\label{tab:lattice-conf}
\fitwidth{\begin{tabular}{ll l ll}
\toprule
$d$ & IC & model & one-step MSE & VPT (Lyapunov times)\\
\midrule
32 & 1 & exact map (float32 floor) & $2.7\times10^{-15}$ & $12.87\pm0.16$\\
 &  & HD-CGS (additive, joint solve) & $3.7\times10^{-11}$ & $9.24\pm0.21$\\
 &  & best local method (local quadratic, $r=1$) & $4.5\times10^{-6}$ & $3.99\pm0.19$\\
 &  & local NG-RC (polynomial of the stencil, degree 8) & $1.4\times10^{-3}$ & $0.00\pm0.00$\\
 &  & parallel reservoir (300 nodes per site) & $1.3\times10^{-2}$ & $0.00\pm0.00$\\
 &  & parallel reservoir (1000 nodes per site) & $6.9\times10^{-3}$ & $0.00\pm0.00$\\
\addlinespace
32 & 2 & exact map (float32 floor) & $2.7\times10^{-15}$ & $12.66\pm0.14$\\
 &  & HD-CGS (additive, joint solve) & $4.8\times10^{-11}$ & $9.15\pm0.16$\\
 &  & best local method (local quadratic, $r=1$) & $4.5\times10^{-6}$ & $3.61\pm0.13$\\
 &  & local NG-RC (polynomial of the stencil, degree 8) & $1.4\times10^{-3}$ & $0.00\pm0.00$\\
\addlinespace
64 & 1 & exact map (float32 floor) & $2.7\times10^{-15}$ & $11.99\pm0.12$\\
 &  & HD-CGS (additive, joint solve) & $3.6\times10^{-11}$ & $8.35\pm0.13$\\
 &  & best local method (local quadratic, $r=1$) & $6.4\times10^{-6}$ & $3.44\pm0.14$\\
 &  & local NG-RC (polynomial of the stencil, degree 8) & $1.4\times10^{-3}$ & $0.00\pm0.00$\\
\addlinespace
\bottomrule
\end{tabular}
}
\end{minipage}\par
\addvspace{10pt}

\noindent\begin{minipage}{\textwidth}
\captionsetup{type=table}
\centering
\caption{R2 on flows (fresh seeds 5--6): valid prediction time in Lyapunov times (mean over 40 test trajectories) of
R2, of R1's generator on the same data, of SINDy and of local NG-RC (one-step stencil polynomial), with the
exact solver from float32 states as the ceiling; and R2's one-step test MSE. Bold: within 5\% of the highest among
R2, SINDy and NG-RC.}
\label{tab:v3flows}
\fitwidth{
\begin{tabular}{lc lllll l}
\toprule
System & seed & second rule & first rule & SINDy & NG-RC (local) & exact solver & one-step MSE\\
\midrule
Kuramoto--Sivashinsky & 5 & \best{$12.08$} & $12.08$ & $2.49$ & $0.04$ & $13.39$ & $6.9\times10^{-11}$\\
Kuramoto--Sivashinsky & 6 & \best{$9.17$} & $9.17$ & $0.41$ & $0.04$ & $12.66$ & $4.4\times10^{-10}$\\
Lorenz-96 & 5 & \best{$13.35$} & $12.09$ & \best{$13.34$} & $8.53$ & $13.53$ & $2.5\times10^{-14}$\\
Lorenz-96 & 6 & \best{$12.45$} & $11.13$ & \best{$12.29$} & $7.56$ & $12.40$ & $2.4\times10^{-14}$\\
Sabra shell model & 5 & \best{$12.50$} & $4.25$ & $7.60$ & -- & $14.60$ & $2.3\times10^{-18}$\\
Sabra shell model & 6 & \best{$12.27$} & $4.78$ & $7.41$ & -- & $14.81$ & $3.5\times10^{-18}$\\
\bottomrule
\end{tabular}
}
\end{minipage}\par

\twocolumn
\section{Further families}\label{app:further}
\subsection{Observation noise (R2)}\label{sec:noise}
Forecasts from noisy inputs are scored against the clean next value; the exact map applied to the noisy inputs is a
reference. In the confirmation (Table~\ref{tab:v3noise}) the noise gate opened on every noisy unit. On the noisy H\'enon maps, unused in development,
validation also chose state cleaning (at $\sigma=10^{-2}$).

\subsection{Coupled map lattice}\label{sec:lattice}
In Table~\ref{tab:lattice-conf}, \hd{}'s error is independent of $d$ (the components see only the stencil), and
its forecasts outlasted the local method's on $\num{lat.32.1.vpt.better}$ of $\num{lat.32.1.vpt.n}$ trajectories at $d=32$. The standard maps are in
\ref{sec:standard}.

\subsection{Smooth flows: Kuramoto--Sivashinsky, Lorenz-96 and a shell model}\label{sec:flows}
Table~\ref{tab:v3flows} gives the flows' confirmation on fresh seeds (on Lorenz-96 R3 gives the same forecast). On Kuramoto--Sivashinsky SINDy recovered the equation's terms but lasted 21\% and 4\%
of \hd{}'s time: on a stiff equation a small error in the fourth-order coefficient is enough. Lorenz-96 is
quadratic, which the stencil polynomial and SINDy's library both hold exactly: \hd{}, SINDy and the exact solver were within 2\% of one another.
On Kuramoto--Sivashinsky seed~6 \hd{} stopped 3.5 Lyapunov times short of the exact solver, the largest gap of the six
units.

In declared extensions, a parallel reservoir computer in Pathak et al.'s grouped form~\cite{pathak2018model} (6000
nodes, selected on closed-loop forecasts) stayed valid for $\num{e4.resv.ks.min}$--$\num{e4.resv.ks.max}$ Lyapunov times
on Kuramoto--Sivashinsky and $\num{e4.resv.l96.min}$--$\num{e4.resv.l96.max}$ on Lorenz-96, and sparse regression fitted
through the integrator, as \hd{}'s field is, for $\num{e4.ks.5}$ and $\num{e4.ks.6}$ on Kuramoto--Sivashinsky,
$\num{e4.l96.min}$--$\num{e4.l96.max}$ on Lorenz-96 and $\num{e4.sabra.min}$--$\num{e4.sabra.max}$ on the shell model,
close to \hd{} (Table~\ref{tab:v3flows}): on these smooth flows the gain over derivative-fitted sparse regression comes
from fitting through the integrator, not from splats.

\section{Further results}\label{app:more}

\subsection{Additive and pairwise lattices}\label{sec:additive-theory}
A diffusively coupled map lattice~\cite{kaneko1984period} on a ring of $d$ sites,
\begin{equation}
  x_i'=(1-\epsilon)\,f(x_i)+\frac{\epsilon}{2}\,\big[f(x_{i-1})+f(x_{i+1})\big],
  \label{eq:cml}
\end{equation}
is learned, as in \ld{}'s lattice mode~\cite{valete2026chaossplat}, as one stencil map
$(x_{i-1},x_i,x_{i+1})\mapsto x_i'$ shared by all sites.

The stencil map of~\eqref{eq:cml} is additive, $x_i'=g_{-1}(x_{i-1})+g_0(x_i)+g_{+1}(x_{i+1})$ with
$g_0=(1-\epsilon)f$ and $g_{\pm1}=\tfrac{\epsilon}{2}f$ (unique up to constants that sum to zero).

A sum of one-dimensional functions is estimated at the
one-dimensional rate~\cite{stone1985additive}, so the three-dimensional stencil costs no more than a one-dimensional
map, and each $g$ inherits $f$'s kinks as points on a line, which one-dimensional hinged splats handle. \hd{} fits
each component as a one-dimensional splat field. For fixed centres and hinges the additive model is linear in all
coefficients, with design $[\Phi_{-1}\ \Phi_0\ \Phi_{+1}]$; \emph{backfitting}~\cite{hastie1990generalized}, which
refits each component to the others' residual, is block Gauss--Seidel on its normal equations and converges when the
blocks are positive definite~\cite{buja1989linear}. \hd{} runs a few sweeps, which also let densification place each
component's splats, and then solves the joint problem directly. Coupled standard maps (\ref{sec:plasma-theory}) are
\emph{pairwise}: a sum of functions of one site and of neighbouring pairs, a second-order ANOVA
decomposition~\cite{stone1985additive} with two-dimensional splat fields as components.

\subsection{Ablation on the confirmation data}\label{sec:v2ablation}
Table~\ref{tab:v2ablation} adds \hd{}'s elements one at a time; the last, crease occlusion, removes the residual
that step~2's footnote describes.

\begin{table*}[t]
\centering
\caption{Ablation of \hd{} on the generalised Lozi map, $d=20$, $n=10^4$, fresh initial conditions: one-step test MSE,
each row adding one element to the one above.}
\label{tab:v2ablation}
\fitwidth{
\begin{tabular}{llll}
\toprule
Model & IC 20 & IC 21 & IC 22\\
\midrule
local polynomial on the full window (no selection) & $2.6\times10^{-1}$ & $2.6\times10^{-1}$ & $2.6\times10^{-1}$\\
+ delay selection: one splat field & $1.2\times10^{-5}$ & $4.8\times10^{-6}$ & $2.1\times10^{-5}$\\
+ hinges & $4.8\times10^{-6}$ & $6.1\times10^{-6}$ & $1.7\times10^{-8}$\\
+ support cap ($P=30$) & $2.3\times10^{-7}$ & $1.1\times10^{-15}$ & $4.0\times10^{-9}$\\
+ pool of 12 fits, median of all & $2.9\times10^{-7}$ & $4.2\times10^{-15}$ & $9.9\times10^{-16}$\\
+ validation filter (without occlusion) & $2.8\times10^{-9}$ & $3.6\times10^{-15}$ & $9.3\times10^{-16}$\\
+ crease occlusion (\hd{}) & \best{$1.3\times10^{-15}$} & \best{$1.0\times10^{-15}$} & \best{$1.0\times10^{-15}$}\\
\bottomrule
\end{tabular}
}
\end{table*}

\subsection{Ablation on further map families}\label{sec:famablation}
A second ablation, pre-registered (its protocol and code were fixed before any of its runs), repeats the steps of Table~\ref{tab:v2ablation} on two families without kinks: the
generalised H\'enon map, $d=20$, and the Mackey--Glass equation, $\tau=30$, each on the confirmation's fresh initial
conditions 20--22 with its data, window and delay selection, $n=10^4$ (Table~\ref{tab:ablfam}). Its three hypotheses
all held. (A1) On every unit, delay selection lowered the one-step error by a larger factor than any later step:
\num{abl.sel.mg.min} to \num{abl.sel.mg.max} on Mackey--Glass, and \num{abl.sel.henon.min} or more on H\'enon, where the
full window chosen on validation (\num{abl.henon.win} delays) does not reach the delays the map uses
($\num{abl.henon.lags}$), so the local polynomial on it forecasts no better than the mean. (A2) On the H\'enon units
the hinges and crease occlusion each changed the error by less than a factor of 2. (A3) On the Mackey--Glass units
crease occlusion was not more than 10\% better than the row before it. In fact every step after selection changed the
error by at most $\num{abl.later.pct}\%$, and on all $\num{abl.same}$ units the hinges and crease occlusion left it
unchanged to every digit stored: on these maps \hd{}'s forecast is that of a splat field on the selected delays, and its
kink-specific steps add run time without changing the forecast.

\begin{table*}[t]
\centering
\caption{Ablation of \hd{} on two map families without kinks, $n=10^4$, fresh initial conditions (pre-registered):
one-step test MSE, each row adding one element to the one above, as in Table~\ref{tab:v2ablation}.}
\label{tab:ablfam}
\fitwidth{
\begin{tabular}{lllllll}
\toprule
 & \multicolumn{3}{c}{generalised H\'enon, $d=20$} & \multicolumn{3}{c}{Mackey--Glass, $\tau=30$}\\
\cmidrule(lr){2-4}\cmidrule(l){5-7}
Model & IC 20 & IC 21 & IC 22 & IC 20 & IC 21 & IC 22\\
\midrule
local polynomial on the full window (no selection) & $1.1$ & $1.1$ & $1.1$ & $2.3\times10^{-9}$ & $2.3\times10^{-9}$ & $2.3\times10^{-9}$\\
+ delay selection: one splat field & $6.2\times10^{-15}$ & $6.1\times10^{-15}$ & $6.1\times10^{-15}$ & $3.1\times10^{-12}$ & $2.1\times10^{-13}$ & $3.4\times10^{-12}$\\
+ hinges & $6.2\times10^{-15}$ & $6.1\times10^{-15}$ & $6.1\times10^{-15}$ & $3.1\times10^{-12}$ & $2.1\times10^{-13}$ & $3.4\times10^{-12}$\\
+ support cap ($P=30$) & $6.2\times10^{-15}$ & $6.1\times10^{-15}$ & $6.1\times10^{-15}$ & $3.1\times10^{-12}$ & $2.1\times10^{-13}$ & $3.4\times10^{-12}$\\
+ pool of 12 fits, median of all & $6.1\times10^{-15}$ & $6.1\times10^{-15}$ & $6.1\times10^{-15}$ & $3.0\times10^{-12}$ & $2.0\times10^{-13}$ & $3.4\times10^{-12}$\\
+ validation filter (without occlusion) & $6.1\times10^{-15}$ & $6.1\times10^{-15}$ & $6.1\times10^{-15}$ & $3.0\times10^{-12}$ & $2.0\times10^{-13}$ & $3.4\times10^{-12}$\\
+ crease occlusion (\hd{}) & $6.1\times10^{-15}$ & $6.1\times10^{-15}$ & $6.1\times10^{-15}$ & $3.0\times10^{-12}$ & $2.0\times10^{-13}$ & $3.4\times10^{-12}$\\
\bottomrule
\end{tabular}
}
\end{table*}

\subsection{Angle observables and the lift}\label{sec:plasma-theory}
The Chirikov standard map~\cite{chirikov1979universal,lichtenberg1992regular},
\begin{equation}
  p'=p+K\sin\theta,\qquad \theta'=\theta+p'\qquad(\mathrm{mod}\ 2\pi),
  \label{eq:standard}
\end{equation}
and chains of such maps with nearest-neighbour coupling~\cite{kaneko1989diffusion} are models of transport in
magnetised plasmas. Observed through the angle, $\theta_{t+1}=\Theta(\theta_t,\theta_{t-1})\bmod2\pi$ with
$\Theta(u,v)=2u-v+K\sin u$. The wrap adds jumps of $2\pi$ along the curves
$\Theta\in2\pi\mathbb{Z}$, which neither local polynomials nor hinges represent, but the jumps carry no information: on
the simply connected square $(0,2\pi)^2$ the wrapped targets determine the continuous lift $\Theta$ up to a constant
multiple of $2\pi$, and it can be recovered from samples.

\begin{proposition}[lifting along a spanning tree]\label{prop:mst}
Let $\Theta$ be continuous with Lipschitz constant $\Lambda$ on a domain containing the training inputs $z_i$, with
wrapped targets $y_i=\Theta(z_i)\bmod2\pi$. Take a spanning tree of the inputs whose edges are shorter than
$h_{\max}$ with $\Lambda h_{\max}<\pi$, and from a root $i_0$ set $\hat\Theta_{i_0}=y_{i_0}$ and, along the tree,
\begin{equation}
  \hat\Theta_i=y_i+2\pi\,\mathrm{round}\big((\hat\Theta_{\mathrm{pa}(i)}-y_i)/2\pi\big).
  \label{eq:mst}
\end{equation}
Then $\hat\Theta_i=\Theta(z_i)+2\pi k_0$ for all $i$, with one integer $k_0$.
\end{proposition}

The minimum spanning tree minimises the longest edge, so it is the natural choice (phase
unwrapping~\cite{itoh1982analysis} on a point cloud). For~\eqref{eq:standard}, $\Lambda\le\sqrt{(2+K)^2+1}$, about 8 at
$K=6$, against a longest tree edge of about $0.14$ for $10^4$ training windows. The lift needs the right inputs: on a
set of delays that misses one, the target is not a function of the set and~\eqref{eq:mst} produces an arbitrary walk.

\paragraph{Method} For an angle observable, delays are selected forward on the wrapped targets (circular
error $\mathrm{wrap}(\hat y-y)$), then eliminated backward on the lifted targets while the lifted local-linear
validation error rises by less than 10\% (valid because the lift stays a function of any superset of the true inputs,
and needed because the wrap jumps can make spurious delays look informative). The tree of Table~\ref{tab:families} is that of the training inputs' 10-nearest-neighbour graph (each component
rooted separately), and validation targets take the branch of their nearest training input. On a lattice of angles, whose small stencil
contains the true inputs, the selection is backward elimination on the lifted targets from the whole stencil.

\subsection{The standard map and coupled standard maps}\label{sec:standard}
On the standard map~\eqref{eq:standard}, fitted to the wrapped targets, every method failed, with circular errors of
order $10^{-1}$: the wrap jumps defeat local fits and hinges alike. On the lifted targets of
Proposition~\ref{prop:mst}, \hd{}'s error was $\num{pfloor.min}$ to $\num{pfloor.max}$ times the floor (fresh results:
Table~\ref{tab:further}); backward elimination returned the true delays in all $\num{pconf.lags.ok}$ of $\num{pconf.rows}$ runs. The lifted
map contains $K\sin\theta_t$, curved and without kinks, which splats approximate rather than represent, so \hd{} is
not at the floor here. On the chain of 32 coupled standard maps, backward elimination on the lifted targets kept
exactly the four inputs of the map, and the interaction screen added exactly the two true pairs; the local polynomial
in Table~\ref{tab:further} uses the same lifted inputs.

\section{Protocol details}\label{app:protocol}
\paragraph{Systems} Generalised H\'enon ($a=1.76$, $b=0.1$) and Lozi ($a=1.4$, $b=0.3$) maps~\eqref{eq:genmaps} of
dimension $d\in\{5,10,20,50,100,200\}$, iterated in extended precision from random initial conditions (IC) near the
origin, observed through $x_1$ and stored in float32: $10^6$ values after a transient of $10^4$, split
chronologically into $9\times10^5$ training, $5\times10^4$ validation and $5\times10^4$ test values; the first
$n=10^4$ training and $2500$ validation values are used, with window $L=\max(25,d+5)$. The Mackey--Glass
equation~\cite{mackey1977oscillation} ($\tau\in\{30,100\}$, sampled every time unit, $L=\tau+6$): $2\times10^5$ values,
split $10^5$ / $5\times10^4$ / $5\times10^4$, of which the same first $n=10^4$ and $2500$ are used. The
coupled map lattice of \ld{}'s lattice example: $d=32$ and $64$ sites of its kinked logistic--tent map~\cite{valle2022chaotical,valle2025forecasting}, $\epsilon=0.3$. The standard map~\eqref{eq:standard}~\cite{chirikov1979universal} with $K=6$ (global
chaos) and $K=2$, $K=1.2$ (mixed phase space), started in the chaotic sea, and a chain of $d=32$ coupled standard
maps~\cite{kaneko1989diffusion} ($K=1.5$, coupling $\beta=0.5$,
$p_i'=p_i+K\sin\theta_i+\beta[\sin(\theta_{i+1}-\theta_i)+\sin(\theta_{i-1}-\theta_i)]$, all angles observed). Three
flows: Lorenz-96~\cite{lorenz1996predictability} ($d=40$, $F=8$, $\Delta t=0.01$); the Kuramoto--Sivashinsky equation~\cite{kuramoto1976persistent,sivashinsky1977nonlinear}
($L=100$, $256$ grid points, $\Delta t=0.25$, ETDRK4); and the Sabra shell model of turbulence~\cite{lvov1998improved}
(16 shells, viscosity $10^{-6}$, sampled every $0.01$, $1.8\times10^5$ training states). A fourth flow has kinks: a ring of $N=16$ diffusively coupled Chua
circuits~\cite{chua1986double} (48 variables; $\dot x_i=\alpha(y_i-x_i-\phi(x_i))+0.1(x_{i+1}-2x_i+x_{i-1})$,
$\dot y_i=x_i-y_i+z_i$, $\dot z_i=-\beta y_i$, $\phi(x)=m_1x+\tfrac12(m_0-m_1)(|x+1|-|x-1|)$, double-scroll parameters
$\alpha=15.6$, $\beta=28$, $m_0=-8/7$, $m_1=-5/7$; RK4 with $h=0.005$, sampled every 0.05), with kinks on the planes
$x_i=\pm1$, which no polynomial library holds unless the breakpoints are given. Three globally coupled networks of
$N=16$ sites~\cite{kaneko1990clustering}, every site observed: logistic~\cite{may1976simple} and tent maps with global coupling 0.1, and
tent maps on a random dense weighted network (coupling 0.3); $10^4$ training, 2500 validation and 5000 test states,
two sites as targets. Lattices and flows: $5\times10^4$ training states ($10^5$--$2\times10^5$ stencil rows sampled)
and 40 test trajectories. Noise of $\sigma\in\{10^{-3},10^{-2}\}$ times the series' standard deviation is added to
every observation of Lozi and H\'enon maps ($d=5,20$). Measured data: the Santa Fe far-infrared laser~\cite{weigend1994time} and
the free-swing runs of an experimental double and triple pendulum~\cite{kaheman2022experimental}.\footnote{Laser: 10\,093 8-bit samples,
chronological split 6000/1500/rest. Pendulums: the outer arm's angular velocity every 10~ms, no filtering; training
run~1, validation run~2, test runs~3--4 of the double and run~3 of the triple pendulum.}

\paragraph{Baselines} LP and the S-map use \ld{}'s validated grids; they are given \hd{}'s selected delays so that
the comparison isolates the model from the selection. On the lattice the same methods run on the stencil. For the standard
map the scores use the circular error $\mathrm{wrap}(\hat\theta-\theta)$. Where the local polynomial's or the S-map's validated neighbour count lies at the edge
of its grid, the grid is extended, up to one less than the number of training points; the local polynomial reached that
limit on the smooth H\'enon maps. On the full window the global polynomial has degree up to 8 (on a lattice, the
parallel NG-RC). The parallel reservoir computer: one echo-state network per site driven by its radius-2 stencil,
weights shared by all sites, spectral radius, input scale, leak and ridge chosen on validation, at 300 and 1000 nodes
per site, on the lattice and, in a declared extension, on the flows. The neural network: eight architectures, then two
more seeds of the best; depth 3 or 4 hidden layers, width 64 or 256, tanh or ReLU, each trained by full-batch Adam in
float32 (15\,000 steps, cosine learning rate from $10^{-3}$), then Adam (2000 steps) and L-BFGS (up to 1000 iterations)
in float64, keeping the checkpoint of lowest validation error. SINDy (PDE-FIND library~\cite{rudy2017data}, strong and weak form~\cite{messenger2021weak}): products of $\{1,u,u^2\}$ and derivatives up to
fourth order on Kuramoto--Sivashinsky, all monomials of degree at most two of the full state on Lorenz-96 and the shell
model; threshold, ridge and form chosen on validation.

\paragraph{Fits through the integrator} At most 80 iterations, stopping at the first that lowers the validation
one-step error by less than 1\%, starting from a fit to eighth-order time differences and keeping the iterate with the
lowest validation one-step error. Lorenz-96: one polynomial of the site stencil shared by all sites (offsets $-2..1$
or $-2..2$, degree 2 or 3, on validation); shell model: a degree-2 polynomial of each shell's scale stencil
(radius~2), ten RK4 substeps per sample; Kuramoto--Sivashinsky: a local linear operator (its symbol, order 4) plus a
local quadratic of the jet (order 1 or 2), through one step of the exponential integrator~\cite{kassam2005fourth}.
On a flow with kinks, the kinks are located by a greedy hinge search on the time-derivative residual, refined by
golden section and kept only if removing one at least doubles the held-out residual.

\paragraph{Development and reserved units} A unit run more than once counts with its first completed run.

\section{Proofs}\label{app:proofs}
\paragraph{Proposition~\ref{prop:kink} (sketch)} At a query at signed distance $r$ from $\Pi$ with $|r|\ge h$ the neighbourhood lies on one side and the fit is
exact. For $|r|<h$, write $F$ locally as an affine function plus $\tfrac12\Delta\,|\nu^\top(z-z_0)|$ ($\nu$ the unit
normal of $\Pi$); the fit reproduces the affine part and the bias is $\tfrac12\Delta$ times the fit's error on the scaled
function $|s|$, $s=\nu^\top(z-z_0)$. By scaling, that error is $h\,\phi(r/h)$ with $\phi$ bounded and independent of
$h$. Averaging the squared bias over the invariant measure gives
$\int_{-h}^{h}\tfrac14\Delta^2h^2\phi(r/h)^2\varrho\,\mathrm{d}r=\tfrac14\Delta^2\varrho h^3\int_{-1}^1\phi^2$, plus terms of higher
order in $h$ from the variation of the density.\qed

\paragraph{Proposition~\ref{prop:exact}} Affine on either side of $\Pi=\{\nu^\top z=c\}$ with gradient jump $\Delta\nu$, $F(z)=\alpha+\gamma^\top z+\tfrac12\Delta|\nu^\top z-c|$ for fixed $\alpha,\gamma$, and
$\tilde P_k$ of~\eqref{eq:hinge} contains, in local coordinates, the affine functions and $|n^\top u-c'|$ with
$n=\nu$, $c'=(c-\nu^\top\mu_k)/\sigma_k$. Setting every splat's coefficients to represent $F$ makes~\eqref{eq:field}
equal to $F$, since $\sum_k a_k=1$. This parameter vector gives zero residual; with full column rank it is the unique
least-squares solution.\qed

\paragraph{Proposition~\ref{prop:mst}} By induction along the tree. If $\hat\Theta_{\mathrm{pa}(i)}=\Theta(z_{\mathrm{pa}(i)})+2\pi k_0$, the candidates
$y_i+2\pi k$ include $\Theta(z_i)+2\pi k_0$, which is within $\Lambda h_{\max}<\pi$ of $\hat\Theta_{\mathrm{pa}(i)}$,
while every other candidate differs from it by a nonzero multiple of $2\pi$ and so lies more than $\pi$ away;
the rounding picks the first.\qed

\end{document}